\documentclass[acmsmall,screen,nonacm]{acmart}
\usepackage{booktabs}
\usepackage{pgfplots}
\pgfplotsset{compat=1.18}
\usepgfplotslibrary{groupplots}
\usetikzlibrary{positioning,arrows.meta,decorations.pathreplacing}
\newcommand{\nTotalOne}{2.36}

\newcommand{\nStepAOne}{1.00}

\newcommand{\nCumAOne}{1.00}

\newcommand{\nStepBOne}{1.05}

\newcommand{\nCumBOne}{1.05}

\newcommand{\nStepCOne}{1.30}

\newcommand{\nCumCOne}{1.36}

\newcommand{\nStepDOne}{1.28}

\newcommand{\nCumDOne}{1.75}

\newcommand{\nStepEOne}{1.35}

\newcommand{\nShareEOne}{35}
\newcommand{\nCumEOne}{2.36}

\newcommand{\nShareCoreOne}{59}

\newcommand{\nTimeShareAOne}{0}
\newcommand{\nTimeShareBOne}{8}
\newcommand{\nTimeShareCOne}{38}
\newcommand{\nTimeShareDOne}{28}
\newcommand{\nTimeShareEOne}{25}

\newcommand{\nSiraEIIIOne}{1.34}

\newcommand{\nOrdTimeCoreOneLo}{50}
\newcommand{\nOrdTimeCoreOneHi}{66}

\newcommand{\nOrdTimeEOneLo}{25}
\newcommand{\nOrdTimeEOneHi}{42}

\newcommand{\nERetPosIIIOne}{1.30}

\newcommand{\nTotalSweep}{2.26}
\newcommand{\nTotalSweepLo}{1.96}
\newcommand{\nTotalSweepHi}{2.92}

\newcommand{\nNoSleepSweep}{1.77}
\newcommand{\nNoSleepSweepLo}{1.64}
\newcommand{\nNoSleepSweepHi}{2.04}

\newcommand{\nStepASweep}{1.00}

\newcommand{\nShareASweep}{0}

\newcommand{\nStepBSweep}{1.05}

\newcommand{\nShareBSweep}{6}

\newcommand{\nStepCSweep}{1.29}

\newcommand{\nShareCSweep}{31}

\newcommand{\nStepDSweep}{1.30}

\newcommand{\nShareDSweep}{33}

\newcommand{\nStepESweep}{1.28}
\newcommand{\nStepESweepLo}{1.09}
\newcommand{\nStepESweepHi}{1.47}

\newcommand{\nShareESweep}{30}

\newcommand{\nShareCoreSweep}{63}
\newcommand{\nShareThreeSweep}{94}
\newcommand{\nTimeShareASweep}{0}
\newcommand{\nTimeShareBSweep}{9}
\newcommand{\nTimeShareCSweep}{38}
\newcommand{\nTimeShareDSweep}{31}
\newcommand{\nTimeShareESweep}{22}
\newcommand{\nTimeShareCoreSweep}{69}
\newcommand{\nSiraTimeCISweep}{38}
\newcommand{\nSiraTimeCIISweep}{35}
\newcommand{\nSiraTimeCIIISweep}{23}

\newcommand{\nSiraTimeDISweep}{31}
\newcommand{\nSiraTimeDIISweep}{34}

\newcommand{\nSiraTimeEISweep}{22}
\newcommand{\nSiraTimeEIISweep}{23}
\newcommand{\nSiraTimeEIIISweep}{38}
\newcommand{\nSiraTimeEIVSweep}{36}
\newcommand{\nSiraCISweep}{1.29}

\newcommand{\nSiraCIISweep}{1.34}

\newcommand{\nSiraCIIISweep}{1.21}

\newcommand{\nSiraCIVSweep}{1.26}

\newcommand{\nSiraDISweep}{1.30}

\newcommand{\nSiraDIISweep}{1.25}

\newcommand{\nSiraDIIISweep}{1.38}

\newcommand{\nSiraDIVSweep}{1.32}

\newcommand{\nSiraEISweep}{1.28}

\newcommand{\nSiraEIISweep}{1.21}

\newcommand{\nSiraEIIISweep}{1.29}

\newcommand{\nSiraEIVSweep}{1.37}

\newcommand{\nOrdShareCoreSweepLo}{55}
\newcommand{\nOrdShareCoreSweepHi}{70}

\newcommand{\nOrdShareDSweepLo}{27}
\newcommand{\nOrdShareDSweepHi}{40}

\newcommand{\nOrdShareESweepLo}{23}
\newcommand{\nOrdShareESweepHi}{38}

\newcommand{\nOrdTimeCoreSweepLo}{53}
\newcommand{\nOrdTimeCoreSweepHi}{69}

\newcommand{\nOrdTimeCSweepLo}{21}
\newcommand{\nOrdTimeCSweepHi}{38}

\newcommand{\nOrdTimeDSweepLo}{30}
\newcommand{\nOrdTimeDSweepHi}{34}

\newcommand{\nOrdTimeESweepLo}{22}
\newcommand{\nOrdTimeESweepHi}{38}

\newcommand{\nOrdERetSweepLo}{1.16}
\newcommand{\nOrdERetSweepHi}{1.32}
\newcommand{\nOrdESweepLo}{1.21}
\newcommand{\nOrdESweepHi}{1.37}
\newcommand{\nOrdTimeERetSweepLo}{16}
\newcommand{\nOrdTimeERetSweepHi}{33}

\newcommand{\nERetPosISweep}{1.20}

\newcommand{\nERetPosIISweep}{1.16}

\newcommand{\nERetPosIIISweep}{1.25}

\newcommand{\nERetPosIVSweep}{1.32}

\newcommand{\nCoreBelowSweep}{three}
\newcommand{\nCoreMinTraceSweep}{40}
\newcommand{\nERetSweep}{1.20}

\newcommand{\nRetDSweep}{1.06}

\newcommand{\nTimeShareERetSweep}{16}

\newcommand{\nTotalLong}{2.36}

\newcommand{\nShareELong}{36}

\newcommand{\nShareCoreLong}{59}

\newcommand{\nRoundOneLo}{2.34}
\newcommand{\nRoundOneHi}{2.39}

\newcommand{\nRoundSweepLo}{2.25}
\newcommand{\nRoundSweepHi}{2.28}

\newcommand{\nLongFoto}{2.79}
\newcommand{\nLongFotoShort}{3.12}
\newcommand{\nStepMaxOne}{1.45}

\newcommand{\nDevTraceMed}{0.4}
\newcommand{\nDevTraceQ}{4}
\newcommand{\nDevTraceMax}{15}
\newcommand{\nLibQueue}{1.39}

\newcommand{\nLadderLib}{3.30}

\newcommand{\nOrigAll}{16.81}

\newcommand{\nOrigToTuned}{7.10}

\newcommand{\nOrigSame}{13.54}

\newcommand{\nOrigCode}{11.48}

\newcommand{\nLadderTotal}{2.37}

\newcommand{\nLadderFlagsC}{1.24}

\newcommand{\nAfterA}{2.35}

\newcommand{\nKipsAfterA}{1618}
\newcommand{\nAfterB}{2.25}

\newcommand{\nKipsAfterB}{1695}
\newcommand{\nAfterC}{1.73}

\newcommand{\nKipsAfterC}{2202}
\newcommand{\nAfterD}{1.35}

\newcommand{\nKipsAfterD}{2823}
\newcommand{\nKipsOrig}{227}
\newcommand{\nKipsCevikPlain}{3080}
\newcommand{\nKipsOrigPgo}{333}
\newcommand{\nKipsTunedLib}{1158}
\newcommand{\nKipsTuned}{1614}
\newcommand{\nKipsCevik}{3825}
\newcommand{\nAgainTotal}{2.38}

\newcommand{\nAgainA}{1.00}
\newcommand{\nAgainB}{1.04}
\newcommand{\nAgainC}{1.30}
\newcommand{\nAgainD}{1.29}
\newcommand{\nAgainE}{1.36}
\newcommand{\nAgainDev}{1}
\newcommand{\nUndoTag}{1.00}

\newcommand{\nUndoBit}{1.07}

\newcommand{\nRetB}{1.04}

\newcommand{\nSzInstr}{168}
\newcommand{\nSzReqOld}{120}
\newcommand{\nSzReqNew}{72}
\newcommand{\nSzInstrNew}{200}
\newcommand{\nSzFillOld}{184}
\newcommand{\nSzFillMid}{104}
\newcommand{\nCheckSteps}{280}
\newcommand{\nCheckVariants}{364}
\newcommand{\nCheckVariantsN}{13}
\newcommand{\nCheckShadow}{112}
\newcommand{\nCheckSweep}{108}
\newcommand{\nCheckLong}{9}
\newcommand{\nCheckMultiMain}{24}
\newcommand{\nCheckMulti}{144}
\newcommand{\nCheckSilent}{12}
\newcommand{\nCheckFuzz}{600}
\newcommand{\nFuzzConf}{300}
\newcommand{\nCheckAdv}{12}
\newcommand{\nCheckPromise}{24}
\newcommand{\nCheckTotal}{1689}
\newcommand{\nPromiseWrong}{12}
\newcommand{\nHeavySpp}{2.10}

\newcommand{\nHeavyAmpm}{1.42}

\newcommand{\nPromiseAll}{2.21}

\newcommand{\nPromisePf}{2.08}

\newcommand{\nPromiseNone}{1.88}

\newcommand{\nPromiseCostCevik}{1.31}
\newcommand{\nPromiseCostTuned}{1.12}
\newcommand{\nRelAll}{16.72}

\newcommand{\nRelOpt}{12.01}

\newcommand{\nRelOrig}{1.01}

\newcommand{\nRelOrigOpt}{0.96}

\newcommand{\nTimeShareEBound}{30}
\newcommand{\nTimeShareCoreBound}{63}
\newcommand{\nTimeShareELo}{8}
\newcommand{\nTimeShareEHi}{34}
\newcommand{\nIdleTuned}{20}

\newcommand{\nIdleBoundOfTuned}{1.27}
\newcommand{\nCounterCostTuned}{1.21}

\newcommand{\nIdleBoundOfB}{1.37}

\newcommand{\nIdleD}{30}

\newcommand{\nIdleBoundOfD}{1.48}

\newcommand{\nIdleE}{3}

\newcommand{\nIdleCountE}{16}

\newcommand{\nIdleDearerB}{29}
\newcommand{\nIdleRing}{23}
\newcommand{\nIdleTickLo}{65}
\newcommand{\nIdleTickHi}{94}
\newcommand{\nIdleTickAvg}{85}
\newcommand{\nIdleTimeLo}{4}
\newcommand{\nIdleTimeHi}{32}
\newcommand{\nIdleTimeAvg}{20}

\newcommand{\nIdleBound}{1.25}

\newcommand{\nIdleBoundAll}{1.27}

\newcommand{\nBoundOverB}{four}
\newcommand{\nBoundOverBMax}{3}

\newcommand{\nLayA}{1.01}
\newcommand{\nLayALo}{1.00}
\newcommand{\nLayAHi}{1.02}

\newcommand{\nLayBLo}{1.03}
\newcommand{\nLayBHi}{1.05}

\newcommand{\nLayCLo}{1.28}
\newcommand{\nLayCHi}{1.30}

\newcommand{\nLayDLo}{1.27}
\newcommand{\nLayDHi}{1.30}

\newcommand{\nLayELo}{1.33}
\newcommand{\nLayEHi}{1.36}

\newcommand{\nLaySpread}{1.5}
\newcommand{\nMCIm}{2.52}

\newcommand{\nMCIp}{2.18}

\newcommand{\nMCIVm}{2.08}

\newcommand{\nMCIVp}{1.97}

\newcommand{\nMCVIIIm}{2.03}

\newcommand{\nMCNoSleepVIIIm}{1.71}

\newcommand{\nMCSleepVIIIm}{1.19}

\newcommand{\nMCVIIIp}{1.95}

\newcommand{\nMCNoSleepVIIIp}{1.69}

\newcommand{\nMCExpVIII}{2.23}
\newcommand{\nMCExpNoSleepVIII}{1.78}
\newcommand{\nMCExpSleepVIII}{1.26}
\newcommand{\nIdleEight}{0.01}
\newcommand{\nIzAA}{1.04}
\newcommand{\nIzAB}{1.00}
\newcommand{\nIzAC}{0.99}
\newcommand{\nIzAD}{0.97}
\newcommand{\nIzAE}{1.00}
\newcommand{\nIzAF}{0.99}
\newcommand{\nIzAG}{1.01}
\newcommand{\nIzAH}{0.99}
\newcommand{\nIzAI}{1.01}
\newcommand{\nIzAJ}{1.00}
\newcommand{\nIzBA}{1.05}
\newcommand{\nIzBB}{1.04}
\newcommand{\nIzBC}{1.02}
\newcommand{\nIzBD}{1.05}
\newcommand{\nIzBE}{1.07}
\newcommand{\nIzBF}{1.08}
\newcommand{\nIzBG}{1.09}
\newcommand{\nIzBH}{1.02}
\newcommand{\nIzBI}{1.06}
\newcommand{\nIzBJ}{1.05}
\newcommand{\nIzCA}{1.30}
\newcommand{\nIzCB}{1.32}
\newcommand{\nIzCC}{1.30}
\newcommand{\nIzCD}{1.36}
\newcommand{\nIzCE}{1.29}
\newcommand{\nIzCF}{1.27}
\newcommand{\nIzCG}{1.23}
\newcommand{\nIzCH}{1.29}
\newcommand{\nIzCI}{1.23}
\newcommand{\nIzCJ}{1.29}
\newcommand{\nIzDA}{1.38}
\newcommand{\nIzDB}{1.48}
\newcommand{\nIzDC}{1.25}
\newcommand{\nIzDD}{1.26}
\newcommand{\nIzDE}{1.28}
\newcommand{\nIzDF}{1.23}
\newcommand{\nIzDG}{1.26}
\newcommand{\nIzDH}{1.34}
\newcommand{\nIzDI}{1.28}
\newcommand{\nIzDJ}{1.30}
\newcommand{\nIzEA}{1.09}
\newcommand{\nIzEB}{1.43}
\newcommand{\nIzEC}{1.47}
\newcommand{\nIzED}{1.21}
\newcommand{\nIzEE}{1.11}
\newcommand{\nIzEF}{1.32}
\newcommand{\nIzEG}{1.31}
\newcommand{\nIzEH}{1.44}
\newcommand{\nIzEI}{1.19}
\newcommand{\nIzEJ}{1.28}

\setcopyright{none}
\newcommand{\sys}{\c{C}evik}
\newcommand{\code}[1]{\texttt{#1}}
\newcommand{\rng}[1]{(\csname n#1Lo\endcsname--\csname n#1Hi\endcsname)}
\newcommand{\ci}[1]{[\csname n#1CiLo\endcsname, \csname n#1CiHi\endcsname]}
\newcommand{\val}[1]{\csname n#1\endcsname}

\definecolor{cA}{HTML}{1F5FA8}
\definecolor{cB}{HTML}{D9822B}
\definecolor{cC}{HTML}{8A9BB0}
\colorlet{s0}{black!9}\colorlet{sA}{cC!75}\colorlet{sB}{cC!75!black}\colorlet{sC}{cA}\colorlet{sD}{cA!55}\colorlet{sE}{cB}

\pgfplotsset{ybar legend/.style={legend image code/.code={\draw[##1,draw=none] (0cm,-0.08cm) rectangle (0.22cm,0.14cm);}},every x tick label/.append style={text depth=0.6ex,text height=1.6ex}}
\hypersetup{keeppdfinfo}
\begin{document}
\title[\c{C}evik: A Faster ChampSim with Byte-for-Byte Identical Output]{\c{C}evik: A Faster ChampSim with Byte-for-Byte Identical Output}

\author{O\u{g}uz Ergin}
\orcid{0000-0003-2701-3787}
\email{oergin@etu.edu.tr}
\affiliation{\institution{TOBB University of Economics and Technology}\city{Ankara}\country{T\"urkiye}}
\affiliation{\institution{University of Sharjah}\city{Sharjah}\country{United Arab Emirates}}

\begin{abstract}
Computer architects evaluate new ideas on cycle-level simulators, and the speed of the simulator limits how many programs and configurations a study can cover. Most ways of making a simulator faster change its results, because they sample the program, simplify the model or relax the timing. The alternative is to run the same model faster. Many techniques for this purpose are known, but simulators adopt them together with a new model, so their contribution at identical output is not known.

This paper answers the question for ChampSim, a widely used trace-driven simulator of out-of-order processors. We first build a tuned version of ChampSim that contains the simple improvements we find, and use it as the baseline. We then rebuild the simulator in five steps and measure the speed after each step. The steps change how units exchange messages, how a cache processes its queues, how the core stores instructions, how loads and stores find each other, and what a unit does when it has no work. We call the result \sys{}. Its text and statistics files are byte-for-byte identical to those of the original in all our tests.

In a sweep of 12 configurations over nine memory-intensive and compute-intensive traces, \sys{} is \nTotalSweep{} times as fast as the tuned baseline on average. With eight simulated cores, the factor is about two. Three steps give most of the gain: one ring buffer for all instructions, load and store queues that are searched only where needed, and sleeping units. Sleeping is the best-known of them. In the baseline, \nIdleTickAvg\% of all updates of units such as cores and caches make no progress. Such an update is already cheap, however, and sleeping makes the simulator only \nOrdESweepLo{} to \nOrdESweepHi{} times as fast, depending on which steps come before it. We therefore measure the last three steps in all six orders. In each of them, the two steps inside the core provide more than half of the saved run time on average over the traces, and sleeping between \nOrdTimeESweepLo\% and \nOrdTimeESweepHi\%. We also describe a small contract that lets prefetchers, replacement policies and branch predictors that use the documented interfaces run unchanged, and a mode that checks the sleep decisions at run time.
\end{abstract}

\maketitle

\section{Introduction}
Computer architects rarely build a chip to test an idea. They change a simulator, run a set of programs on it and compare the number of cycles with and without the idea. A cycle-level simulator updates a model of every queue, cache and execution unit for every clock cycle of the simulated processor. This detail makes it slow. The simulator we study in this paper, ChampSim~\cite{gober2022champsim}, simulates about \nKipsOrig{} thousand instructions per second when it is built as distributed, while the processor it models executes billions. A single study often needs many workloads, several versions of the idea and several processor configurations. For example, a study of RowHammer protection simulates 90 workloads of four programs with eight protection mechanisms~\cite{canpolat2024breakhammer}, and a study of DRAM refresh simulates 125 workloads of eight programs with 200 million instructions per core~\cite{yaglikci2022hira}. The speed of the simulator therefore decides how much of this space a researcher can explore.

There are two ways to make a simulator faster. The first way is to simulate less. A simulator can run only selected parts of a program~\cite{sherwood2002simpoint,wunderlich2003smarts}, replace a detailed core by a simpler model~\cite{carlson2014sniper}, or let the cores of a multicore processor run with loosely synchronized clocks~\cite{sanchez2013zsim}. These methods give large gains and are often the right choice. Their results, however, differ from those of the detailed model, and the difference has to be kept smaller than the effect under study. The second way is to run the same model faster. The results then stay the same, and a researcher can switch to the faster simulator in the middle of a project and still compare new numbers with old ones.

This paper is about the second way. Many techniques for it are known. Simulators keep lists of ready instructions instead of searching the instruction window~\cite{austin2002simplescalar}, store cache tags in contiguous arrays~\cite{sanchez2013zsim}, keep instructions in place in a ring buffer~\cite{yourst2007ptlsim}, or skip cycles in which nothing happens. These techniques usually arrive together, as part of a new simulator with its own processor model. Two simulators with different models cannot show what one technique contributes, because the results and the amount of simulated work differ as well. A developer who wants to speed up an existing simulator thus has a long list of candidates but no measurement that says which of them matter.

\textbf{Our goal} is to measure how much these techniques contribute when the model and its output stay exactly the same. We choose ChampSim for two reasons. It is widely used in research and in competitions on prefetching, cache replacement and branch prediction, so a faster version is useful by itself. It is also built around modules that users write, which makes the requirement of identical output harder and more realistic: the faster simulator has to give the same results for code that its developers have never seen.

Three choices make the measurement meaningful. The first is the baseline. We do not compare against the original ChampSim. Simple corrections, compiler options and a faster memory allocator together make it \nOrigToTuned{} times as fast. We put all of them into a \emph{tuned baseline}, and we count only what goes beyond it. The second choice is to divide the difference between the tuned baseline and our final version into five steps, each a group of related techniques. Each step is a complete simulator with identical output, so its speed can be measured directly. We also change the order of the steps, because the contribution of a step depends on the steps before it. Finally, we compare the printed output byte by byte with that of the original simulator, over \nCheckTotal{} pairs of runs that include randomly generated configurations, one to eight cores, and modules written to break our assumptions.

We call the final simulator \textbf{\sys}.\footnote{\sys{} is the Turkish word for \emph{agile}. It is pronounced ``cheh-VICK''.} In a sweep of 12 configurations, \sys{} is \nTotalSweep{} times as fast as the tuned baseline on average over nine traces, and between \nTotalSweepLo{} and \nTotalSweepHi{} times as fast on the individual traces. With four and eight simulated cores, the average factor is between \nMCVIIIp{} and \nMCIVm{}. In the base configuration, it is \nTotalOne{} times as fast as the tuned baseline and \nOrigAll{} times as fast as the original ChampSim.

The gain has three main sources with similar speedup factors. In our main order, the instruction ring makes the simulator \nStepCSweep{} times as fast, the new load and store queues \nStepDSweep{} times, and sleeping \nStepESweep{} times. Faster cache queues give \nStepBSweep. Smaller messages between the units give no measurable gain by themselves, but the later steps build on them. The large total comes from the product of these factors.

Idle work is not the main cost once the simple corrections are in place. In the tuned baseline, between \nIdleTickLo\% and \nIdleTickHi\% of all unit updates make no progress. Skipping them seems to promise a simulator that is several times faster. In fact they take only \nIdleTimeLo\% to \nIdleTimeHi\% of the time. If they and the main loop around them cost nothing at all, the baseline would be \nIdleBoundAll{} times as fast on average. This bound grows to \nIdleBoundOfD{} once the other updates have become cheaper, and sleeping then reaches a factor of \nStepEOne{} in the same base configuration.

Most of the time goes into the updates that do have work, and these updates move and search many records. Most of our gain comes from one principle, applied in different places: \emph{an update should touch only the state that changes in that update}. An instruction that enters the next pipeline stage should not be copied. A search for a load that can be sent should not visit the loads that wait.

The way a gain is reported also decides what one concludes from it. The speedup of a step depends on the steps before it: the load and store queues give a factor between \nSiraDIISweep{} and \nSiraDIIISweep, depending on the order. The run time that a step saves depends on the order as well. Sleeping provides \nSiraTimeEIVSweep\% to \nSiraTimeEIIISweep\% of the saved time when it comes before the instruction ring and \nSiraTimeEISweep\% to \nSiraTimeEIISweep\% when it comes after it, partly because the ring already makes an idle update cheaper. A single order can therefore mislead, and we report the range over all six orders of the last three steps. The baseline has a similar influence. If the tuned baseline used the queue class of the C++ library, \code{std::deque}, instead of our contiguous queues, it would be slower by a factor of \nLibQueue. This factor is as large as that of a whole step. A study that leaves this class in its baseline would credit that factor to its own design.

This paper makes the following contributions.
\begin{itemize}
\item We measure, for the first time to our knowledge, how much five groups of known techniques contribute, applied one after the other and with the last three in all six orders, to the speed of an out-of-order processor simulator whose output is kept byte-for-byte identical (Section~\ref{sec:results}).
\item We show with a direct measurement that unit updates without progress are the large majority, but that skipping all of them, together with the main-loop overhead of idle cycles, can give the tuned baseline an estimated average factor of only \nIdleBoundAll{} (Section~\ref{sec:motivation}).
\item We describe a contract between a sleeping simulator and user-written modules. It is safe by default, and a \emph{shadow mode} checks at run time that a sleeping unit really had no work (Section~\ref{sec:contract}).
\item We present \sys{}, a version of ChampSim that is \nTotalSweep{} times as fast as a tuned baseline, with a test method for identical output that others can reuse (Section~\ref{sec:correct}).
\end{itemize}

\section{Background: ChampSim}
\label{sec:background}
\begin{figure}[t]
\centering
\begin{tikzpicture}[font=\footnotesize,
u/.style={draw=cA!75!black,line width=0.5pt,rounded corners=2pt,fill=cA!14,align=center},
md/.style={draw=cB!85!black,line width=0.4pt,rounded corners=2.2mm,fill=cB!22,font=\scriptsize,inner xsep=1.6mm,inner ysep=0pt,minimum height=4mm,text height=1.35ex,text depth=0.35ex},
corepart/.style={draw=cA!55,line width=0.4pt,rounded corners=1pt,fill=white,font=\scriptsize,inner sep=0pt,minimum width=17mm,minimum height=4mm,text height=1.35ex,text depth=0.35ex},
a/.style={{Stealth[length=1.7mm]}-{Stealth[length=1.7mm]},line width=0.6pt,black!70},
rg/.style={draw=black!25,line width=0.4pt,rounded corners=3pt,fill=black!3}]
\draw[rg] (-0.15,-1.95) rectangle (8.75,2.32); \draw[rg] (9.00,-1.95) rectangle (13.15,2.32);
\node[anchor=west,text=black!65,font=\scriptsize\itshape] at (-0.1,2.07) {one for each core}; \node[anchor=west,text=black!65,font=\scriptsize\itshape] at (9.05,2.07) {shared by all cores};
\node[u,minimum width=22mm,minimum height=36mm] (c) at (1.1,0) {};
\node at (1.1,1.52) {\textbf{core}}; \node[md,inner xsep=0.7mm] at (1.1,0.98) {branch predictor};
\node[corepart] at (1.1,0.18) {ROB}; \node[corepart] at (1.1,-0.42) {load queue}; \node[corepart] at (1.1,-1.02) {store queue};
\node[u,minimum width=33mm,minimum height=10mm] (i) at (4.5,1.3) {}; \node at (4.5,1.57) {\textbf{L1I}};
\node[md,minimum width=14mm] at (3.68,1.1) {prefetcher}; \node[md,inner xsep=1mm,minimum width=16mm] at (5.28,1.1) {replacement};
\node[u,fill=cC!30,minimum width=33mm,minimum height=6mm] (t) at (4.5,0) {TLBs, page walker};
\node[u,minimum width=33mm,minimum height=10mm] (d) at (4.5,-1.3) {}; \node at (4.5,-1.03) {\textbf{L1D}};
\node[md,minimum width=14mm] at (3.68,-1.5) {prefetcher}; \node[md,inner xsep=1mm,minimum width=16mm] at (5.28,-1.5) {replacement};
\node[u,minimum width=18mm,minimum height=16mm] (l2) at (7.7,0) {}; \node at (7.7,0.53) {\textbf{L2}};
\node[md,minimum width=16mm] at (7.7,0.05) {prefetcher}; \node[md,inner xsep=1mm,minimum width=16mm] at (7.7,-0.47) {replacement};
\node[u,minimum width=18mm,minimum height=16mm] (llc) at (10.15,0) {}; \node at (10.15,0.53) {\textbf{LLC}};
\node[md,minimum width=16mm] at (10.15,0.05) {prefetcher}; \node[md,inner xsep=1mm,minimum width=16mm] at (10.15,-0.47) {replacement};
\node[u,fill=cC!30,minimum width=13mm,minimum height=16mm] (m) at (12.35,0) {\textbf{DRAM}};
\draw[a] (c.east|-i) -- (i.west); \draw[a] (c.east|-d) -- (d.west); \draw[a] (i) -- (t); \draw[a] (t) -- (d); \draw[a] (t) -- (l2);
\draw[a] (i.east) -| (l2.north); \draw[a] (d.east) -| (l2.south); \draw[a] (l2) -- (llc); \draw[a] (llc) -- (m);
\end{tikzpicture}
\caption{The processor that ChampSim models, simplified. A blue or gray box is a unit that the main loop updates in every cycle of the unit. The box for address translation stands for several units. The caches ask the TLBs for translations, and the page walker reads the page table through L1D. An arrow is a channel, which carries requests in one direction and responses in the other. The orange labels are modules written by users. Every cache can have its own prefetcher and replacement policy.}
\label{fig:sys}
\Description{Block diagram. Each core has a branch predictor, a ROB, a load queue and a store queue, and is connected to its L1I and L1D. Both connect to L2 and to the box with the TLBs and the page walker, which also connects to L2. L2 connects to the LLC, and the LLC to DRAM. All cores share the LLC and DRAM. Every cache contains a prefetcher and a replacement policy as modules.}
\end{figure}
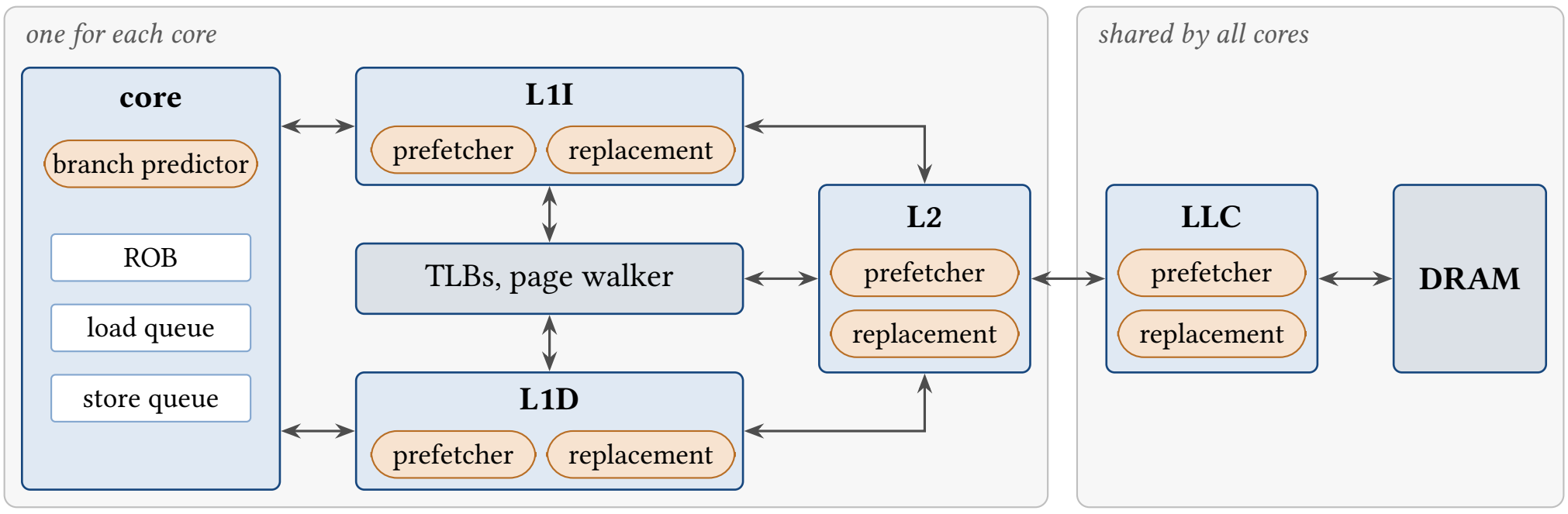

ChampSim reads a trace of executed instructions and computes how many cycles a modeled processor needs for them. Figure~\ref{fig:sys} shows the model. Each core fetches instructions from the trace, predicts branches, and passes instructions through a decode buffer and a dispatch buffer into the reorder buffer (ROB). An instruction that is found in the decoded instruction buffer (DIB) does not need the decoder and waits in a separate queue instead of the decode buffer. Instructions wait in the ROB until their input registers are ready, execute, and leave in program order. Loads and stores go through a load queue (LQ) and a store queue (SQ) to the first-level data cache (L1D). A cache that does not hold a block sends a request to the next level, and the last-level cache (LLC) sends it to main memory (DRAM). Address translation has its own caches, called TLBs, and a page-table walker, which send requests in the same way.

\textbf{Units and channels.} The program consists of \emph{units}: the cores, the caches, the page-table walkers and the memory controller. The main loop advances a global clock and calls an update function of every unit once per cycle of that unit. An update returns the number of things that made progress, which the simulator uses to detect a deadlock. Units exchange requests and data through \emph{channels}, which contain queues for reads, writes, prefetches and returned data. The one direct call between units is that the core reports each branch to the prefetcher of its L1I. Queues have limited sizes, and a unit that finds a queue full tries again in the next cycle and counts the attempt.

\textbf{Modules.} A user adds a new idea as a \emph{module}. ChampSim defines interfaces for branch predictors, branch target buffers, prefetchers and replacement policies. The simulator calls a module when something relevant happens, for example when a cache looks up an address. A prefetcher also has a function that the simulator calls in every cycle. A module receives a pointer to the cache or core that owns it and can read, and in some cases write, the state of the owner.

\textbf{Output.} At the end of a run, ChampSim prints statistics such as the number of cycles, the accesses to each cache by type, the delays in the DRAM controller and the reasons for branch mispredictions. It can also write them to a file. Some statistics count events in which nothing progresses, for example the number of attempts that find the write queue of the DRAM controller full. These counters matter later: a simulator that skips a cycle still has to count what that cycle would have counted.

\section{Where the Time Goes}
\label{sec:motivation}
Before we change the simulator, we ask where it spends its time. We use the tuned baseline, whose construction Section~\ref{sec:baseline} describes, because the answer for the original version would mostly reflect problems that are simple to correct.

Skipping idle work is a natural first idea. A core that waits for main memory for hundreds of cycles does nothing in most of them, and yet the main loop updates it in every cycle. We therefore add a counter to the main loop. We call an update that makes no progress an \emph{idle update}. For each update of each unit the counter records whether it is idle and how long it takes, using the time-stamp counter of the processor. The counter makes the baseline \nCounterCostTuned{} times slower. We measure the cost of reading the time-stamp counter and subtract it for every reading.

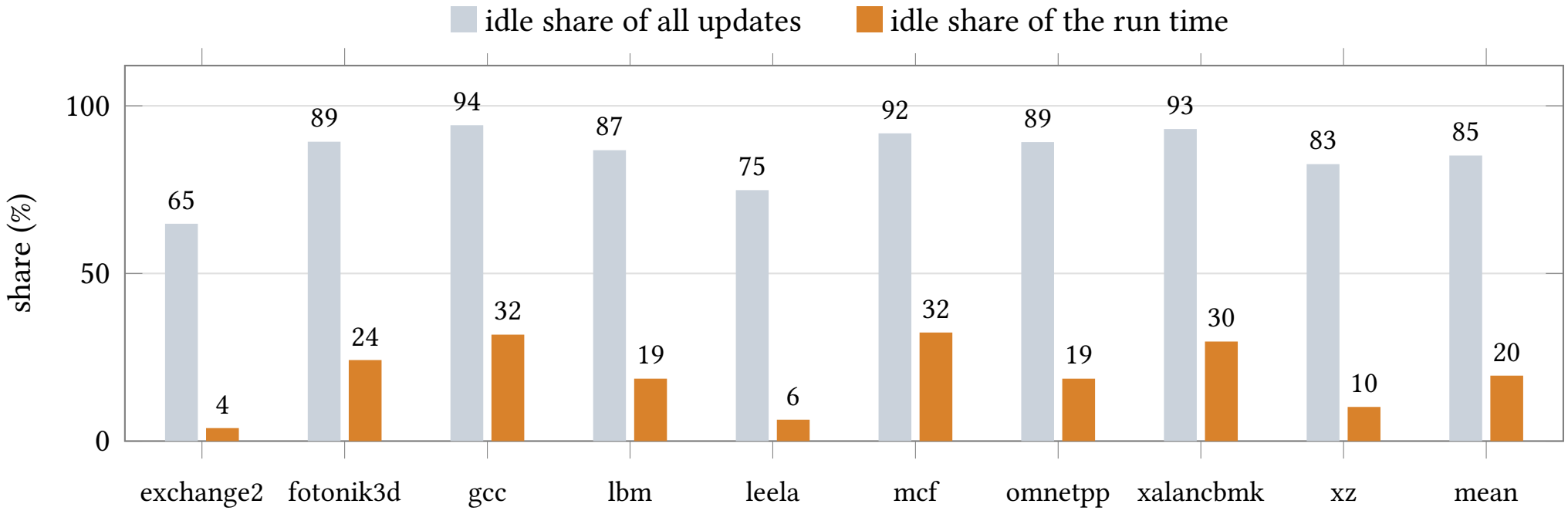
\begin{figure}[t]
\centering
\begin{tikzpicture}
\begin{axis}[width=\linewidth,height=48mm,ybar,bar width=8pt,ymin=0,ymax=112,ylabel={share (\%)},symbolic x coords={exchange2,fotonik3d,gcc,lbm,leela,mcf,omnetpp,xalancbmk,xz,mean},xtick=data,x tick label style={font=\scriptsize},y tick label style={font=\footnotesize},label style={font=\footnotesize},ymajorgrids,grid style={black!12},axis line style={black!50},tick style={black!50},legend style={at={(0.5,1.03)},anchor=south,legend columns=-1,/tikz/every even column/.append style={column sep=4mm},draw=none,font=\footnotesize},enlarge x limits=0.06,nodes near coords,every node near coord/.append style={font=\scriptsize,/pgf/number format/precision=0,/pgf/number format/fixed}]
\addplot[fill=cC!45,draw=none] table[x=ad,y=tik] {uretilen/bos.dat};
\addplot[fill=cB,draw=none] table[x=ad,y=sure] {uretilen/bos.dat};
\legend{idle share of all updates,idle share of the run time}
\end{axis}
\end{tikzpicture}
\caption{Idle updates in the tuned baseline, as a share of all updates and as a share of the total run time. An update is idle if it makes no progress. One core, no prefetching.}
\label{fig:idle}
\Description{Bar chart over nine traces and their mean. Updates without progress are the large majority of updates for every trace, but the time spent in them is much smaller.}
\end{figure}

Figure~\ref{fig:idle} shows the result. Between \nIdleTickLo\% and \nIdleTickHi\% of the updates are idle. The average is \nIdleTickAvg\%. Their share of the time is much smaller. Idle updates take \nIdleTimeAvg\% of the run time on average, and at most \nIdleTimeHi\%. An idle update is short, because the baseline already checks early whether a queue is empty. The result therefore describes a simulator in which such simple checks are in place. If all idle updates were free, the baseline would run \nIdleBound{} times as fast on average. If we also remove the main-loop overhead of the cycles in which no unit progresses, the factor becomes \nIdleBoundAll{} \rng{IdleBoundAll}. This is an estimate of the upper bound for every technique that skips idle units or idle cycles in the tuned baseline. It assumes that the other updates cost the same as before, so a single trace can exceed it slightly.

The rest of the time is spent in the minority of updates that make progress. With a profiler and by reading the code, we find three patterns in them.
\begin{enumerate}
\item \emph{Records move.} Between the trace and its retirement, an instruction is in five queues one after the other. Every transition copies its record of \nSzInstr{} bytes. A memory request is copied at every level of the hierarchy, in both directions.
\item \emph{Searches visit everything.} To find the loads that can be sent, the core walks over all entries of the load queue. When a cache block arrives, the core walks over the load queue again to find the loads that wait for it, and each of these loads then searches the ROB for its instruction.
\item \emph{Waiting entries are polled.} A load that waits for a store or for a cache block has nothing to do until a single, known event occurs. The walk over the load queue still examines it whenever another load can be sent.
\end{enumerate}
In all three patterns an update touches much more state than it changes.

\section{Design}
\label{sec:design}
\sys{} follows one rule: \emph{an update touches only the state that changes in it}. We apply the rule in five steps, summarized in Table~\ref{tab:steps}. The steps build on each other, and the simulator is complete and produces identical output after each of them. We order them from the outside to the inside, first the messages between units, then the caches, then the core, and finally the main loop. For each step, we describe what the baseline does, what we change, and why the output stays the same.

\begin{table}[t]
\caption{The tuned baseline and the five steps that lead to \sys{}. Each version contains all changes of the versions above it.}
\label{tab:steps}
\small
\begin{tabular}{@{}llp{84mm}@{}}
\toprule
Version & Name & Change \\
\midrule
Tuned & Tuned baseline & ChampSim with the simple corrections and compiler optimizations (Section~\ref{sec:baseline})\\
+A & Messages & Small, contiguous records between units; waiting instructions as intervals\\
+B & Cache queues & Requests advance in place inside a cache; searches use a separate column of addresses\\
+C & Instruction ring & One ring buffer for all pipeline stages; links between instructions inside the records; bitmaps of ready and finished instructions\\
+D & Load and store queues & Sets of free, ready and waiting loads; address filter for stores; direct links to instructions\\
+E & Sleeping & Units without work sleep until a known time or an incoming message; the clock skips cycles in which all units sleep\\
\bottomrule
\end{tabular}
\end{table}

\subsection{Step A: Messages between Units}
A request in ChampSim carries the list of instructions that wait for it. When two instructions need the same block, the cache merges their requests and joins the two lists. In the baseline each list is an array inside the record, with space for six instruction numbers. A longer list allocates memory. Every copy of a request copies the list, and every merge builds a new one. A request also carries a list of the queues to which the response has to go.

\sys{} makes both lists small. The simulator uses the list of waiting instructions only for instruction fetches, since loads are found by their block address. One block holds many consecutive instructions, so we store the waiting instructions as \emph{intervals} of instruction numbers. A new request contains a single interval, which takes two numbers. When a cache accepts the request, it creates a sorted list of intervals outside the record, and from then on the records and the response hold only a pointer to this list. A cache has a fixed and small number of units above it, so the destinations of a response become bits in one machine word. After these changes, a request has \nSzReqNew{} instead of \nSzReqOld{} bytes, contains no memory of its own, and can be copied as a block of bytes. The record of an outstanding miss shrinks from \nSzFillOld{} to \nSzFillMid{} bytes.

The new messages also change the code that handles them. The page-table walker and the memory controller send their responses directly to the channels, and the channels contain the calls that step E uses to wake a unit. The baseline returns early from the update of a unit whose queues are empty. We drop this check for the page-table walker and the memory controller in step A and for the caches in step B, because sleeping replaces it in step E. Section~\ref{sec:steps} measures the effect of this decision with versions that keep the check.

The output stays the same because an interval list describes the same set of instructions as the array, in the same order.

\subsection{Step B: Queues inside a Cache}
A request that enters a cache spends some cycles in a tag-check queue. It then finds its block, or it enters the list of outstanding misses, called miss status holding registers (MSHRs), and later a queue of blocks to be filled. The baseline moves records between queues and searches them by address. After step A, a record of an outstanding miss has \nSzFillMid{} bytes, so a search over 32 of them still walks over more than three kilobytes to compare 32 addresses.

\sys{} advances requests in place and stores what is searched apart from what is not. The addresses of the outstanding misses are in an array of their own, next to the array of the records. The tags of the cache blocks are also in their own array. A lookup in a set of 16 ways then reads 128 consecutive bytes. The original block records remain, because replacement policies can read them. The tag array is only a copy that makes the search faster, and Section~\ref{sec:contract} explains how it stays correct when a module writes to a block directly. In addition, a cache calls its channels directly and no longer through virtual functions. The output stays the same because the requests keep their order in every queue, and a search in the separate arrays compares the same addresses in the same order as before.

\subsection{Step C: One Ring for All Instructions}
In the baseline, each pipeline stage has its own queue of instruction records. Instructions pass from stage to stage in program order. Each stage therefore always contains consecutive instructions: the ROB holds the oldest ones, the dispatch buffer the next ones, and so on up to the instructions just read from the trace. The decode stage has two queues, one for instructions that need the decoder and one for instructions found in the DIB. Only the two queues together contain consecutive instructions.

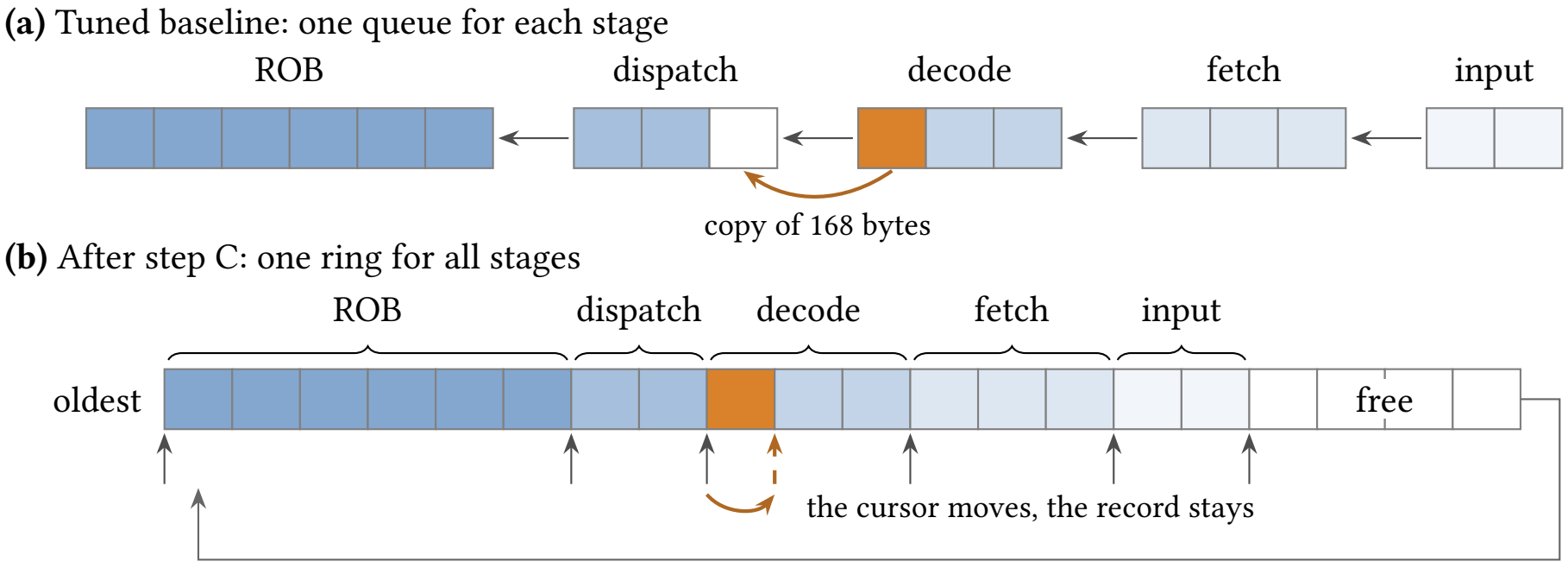
\begin{figure}[t]
\centering
\begin{tikzpicture}[font=\footnotesize,ar/.style={-{Stealth[length=1.6mm]},black!70},cur/.style={-{Stealth[length=1.6mm]},black!70}]
\node[anchor=west] at (-0.75,3.1) {\textbf{(a)} Tuned baseline: one queue for each stage};
\draw[fill=cA!55,draw=black!50] (0.00,2.00) rectangle +(0.52,0.46);\draw[fill=cA!55,draw=black!50] (0.52,2.00) rectangle +(0.52,0.46);\draw[fill=cA!55,draw=black!50] (1.04,2.00) rectangle +(0.52,0.46);\draw[fill=cA!55,draw=black!50] (1.56,2.00) rectangle +(0.52,0.46);\draw[fill=cA!55,draw=black!50] (2.08,2.00) rectangle +(0.52,0.46);\draw[fill=cA!55,draw=black!50] (2.60,2.00) rectangle +(0.52,0.46);
\draw[fill=cA!40,draw=black!50] (3.74,2.00) rectangle +(0.52,0.46);\draw[fill=cA!40,draw=black!50] (4.26,2.00) rectangle +(0.52,0.46);\draw[fill=white,draw=black!50] (4.78,2.00) rectangle +(0.52,0.46);
\draw[fill=cB,draw=black!50] (5.92,2.00) rectangle +(0.52,0.46);\draw[fill=cA!27,draw=black!50] (6.44,2.00) rectangle +(0.52,0.46);\draw[fill=cA!27,draw=black!50] (6.96,2.00) rectangle +(0.52,0.46);
\draw[fill=cA!15,draw=black!50] (8.10,2.00) rectangle +(0.52,0.46);\draw[fill=cA!15,draw=black!50] (8.62,2.00) rectangle +(0.52,0.46);\draw[fill=cA!15,draw=black!50] (9.14,2.00) rectangle +(0.52,0.46);
\draw[fill=cA!6,draw=black!50] (10.28,2.00) rectangle +(0.52,0.46);\draw[fill=cA!6,draw=black!50] (10.80,2.00) rectangle +(0.52,0.46);
\node[above] at (1.56,2.44) {ROB\strut};\node[above] at (4.52,2.44) {dispatch\strut};\node[above] at (6.70,2.44) {decode\strut};\node[above] at (8.88,2.44) {fetch\strut};\node[above] at (10.80,2.44) {input\strut};
\draw[ar] (3.70,2.23) -- (3.16,2.23);\draw[ar] (5.88,2.23) -- (5.34,2.23);\draw[ar] (8.06,2.23) -- (7.52,2.23);\draw[ar] (10.24,2.23) -- (9.70,2.23);\draw[ar,cB!80!black,thick] (6.18,1.98) to[bend left=35] node[below,font=\scriptsize,text=black] {copy of \nSzInstr{} bytes} (5.04,1.98);

\node[anchor=west] at (-0.75,1.3) {\textbf{(b)} After step C: one ring for all stages};
\draw[fill=cA!55,draw=black!50] (0.60,0.00) rectangle +(0.52,0.46);\draw[fill=cA!55,draw=black!50] (1.12,0.00) rectangle +(0.52,0.46);\draw[fill=cA!55,draw=black!50] (1.64,0.00) rectangle +(0.52,0.46);\draw[fill=cA!55,draw=black!50] (2.16,0.00) rectangle +(0.52,0.46);\draw[fill=cA!55,draw=black!50] (2.68,0.00) rectangle +(0.52,0.46);\draw[fill=cA!55,draw=black!50] (3.20,0.00) rectangle +(0.52,0.46);\draw[fill=cA!40,draw=black!50] (3.72,0.00) rectangle +(0.52,0.46);\draw[fill=cA!40,draw=black!50] (4.24,0.00) rectangle +(0.52,0.46);\draw[fill=cB,draw=black!50] (4.76,0.00) rectangle +(0.52,0.46);\draw[fill=cA!27,draw=black!50] (5.28,0.00) rectangle +(0.52,0.46);\draw[fill=cA!27,draw=black!50] (5.80,0.00) rectangle +(0.52,0.46);\draw[fill=cA!15,draw=black!50] (6.32,0.00) rectangle +(0.52,0.46);\draw[fill=cA!15,draw=black!50] (6.84,0.00) rectangle +(0.52,0.46);\draw[fill=cA!15,draw=black!50] (7.36,0.00) rectangle +(0.52,0.46);\draw[fill=cA!6,draw=black!50] (7.88,0.00) rectangle +(0.52,0.46);\draw[fill=cA!6,draw=black!50] (8.40,0.00) rectangle +(0.52,0.46);\draw[fill=white,draw=black!50] (8.92,0.00) rectangle +(0.52,0.46);\draw[fill=white,draw=black!50] (9.44,0.00) rectangle +(0.52,0.46);\draw[fill=white,draw=black!50] (9.96,0.00) rectangle +(0.52,0.46);\draw[fill=white,draw=black!50] (10.48,0.00) rectangle +(0.52,0.46);
\draw[decorate,decoration={brace,amplitude=3pt,raise=2pt}] (0.63,0.46) -- (3.69,0.46) node[midway,above=4pt] {ROB\strut};\draw[decorate,decoration={brace,amplitude=3pt,raise=2pt}] (3.75,0.46) -- (4.73,0.46) node[midway,above=4pt] {dispatch\strut};\draw[decorate,decoration={brace,amplitude=3pt,raise=2pt}] (4.79,0.46) -- (6.29,0.46) node[midway,above=4pt] {decode\strut};\draw[decorate,decoration={brace,amplitude=3pt,raise=2pt}] (6.35,0.46) -- (7.85,0.46) node[midway,above=4pt] {fetch\strut};\draw[decorate,decoration={brace,amplitude=3pt,raise=2pt}] (7.91,0.46) -- (8.89,0.46) node[midway,above=4pt] {input\strut};
\draw[cur] (0.60,-0.42) -- (0.60,-0.03);\draw[cur] (3.72,-0.42) -- (3.72,-0.03);\draw[cur] (4.76,-0.42) -- (4.76,-0.03);\draw[cur] (6.32,-0.42) -- (6.32,-0.03);\draw[cur] (7.88,-0.42) -- (7.88,-0.03);\draw[cur] (8.92,-0.42) -- (8.92,-0.03);
\draw[cur,cB!80!black,dashed,thick] (5.28,-0.42) -- (5.28,-0.03); \draw[ar,cB!80!black,thick] (4.76,-0.5) to[bend right=50] (5.28,-0.5);
\node[anchor=west,font=\scriptsize] at (5.40,-0.62) {the cursor moves, the record stays};
\node[anchor=east] at (0.55,0.23) {oldest}; \node[fill=white,inner sep=1.5pt] at (9.96,0.23) {free};\draw[ar,black!60] (11.00,0.23) -- ++(0.3,0) |- (0.86,-1.0) -- (0.86,-0.45);
\end{tikzpicture}
\caption{An instruction (orange) moves from decode to dispatch. In the baseline, its record is copied into the next queue. In \sys{}, all stages share one ring of records, and a cursor marks each border between two stages. The cursor moves past the record, and the record stays where it is until the instruction retires.}
\label{fig:ring}
\Description{Two drawings. Above, five separate queues named ROB, dispatch, decode, fetch and input, with arrows that copy a record from one queue to the next. Below, one row of cells divided into the same five stages by cursors, followed by free cells, with an arrow from the end back to the start. One cursor moves past the orange record.}
\end{figure}

\sys{} uses this property (Figure~\ref{fig:ring}). All instructions are in a single ring buffer, and a stage is the interval between two cursors. An instruction enters the next stage when a cursor moves past it, and its record is never copied. The decode stage is a single interval, in which one bit of each record tells the two kinds of instructions apart. A record also has a fixed place from fetch to retirement, so other structures can refer to it by its position in the ring.

Fixed positions also make the bookkeeping of waiting instructions simpler. The baseline keeps, for each register, an array of pointers to the instructions that wait for it. In \sys{} these instructions form a linked list that starts at the register, and the links are stored inside the instruction records. The record grows from \nSzInstr{} to \nSzInstrNew{} bytes for this and other links, and step D later adds the positions of loads and stores, for a total of 216 bytes. An instruction whose last input arrives sets its bit in a bitmap of ready instructions, and an instruction that finishes sets its bit in a second bitmap. The core finds the next instruction to execute or to complete by looking for the next bit that is set, in program order starting at the oldest instruction. The baseline has sorted lists of ready and finished instructions instead, into which each instruction has to be inserted at the right place. Several smaller changes also belong to this step. The tags of the DIB are in a contiguous array, and the free registers are in a ring. The trace reader writes new instructions directly into the ring. Additional cursors remember the first instruction that the core has not yet looked up in the DIB and the first one that it has not yet requested from the L1I. The core calls its channels directly, and the width limits of the pipeline stages are plain counters.

The output stays the same because the baseline examines instructions in program order and the bitmaps are read in the same order. The same instructions are therefore chosen in each cycle, also when more instructions are ready than the core can execute.

\subsection{Step D: Load and Store Queues}
The core of the baseline walks over its load queue in every cycle in which some load can still be sent. For each entry, it asks whether the entry is in use, whether the load waits for a store, whether it has been sent already, and whether its time has come. When a block arrives from the cache, the core walks over the queue again for the loads that wait for this block. When an instruction executes, the core searches both queues for its entries. When a load enters the queue, it is compared with the older stores, from the youngest to the oldest, until one matches.

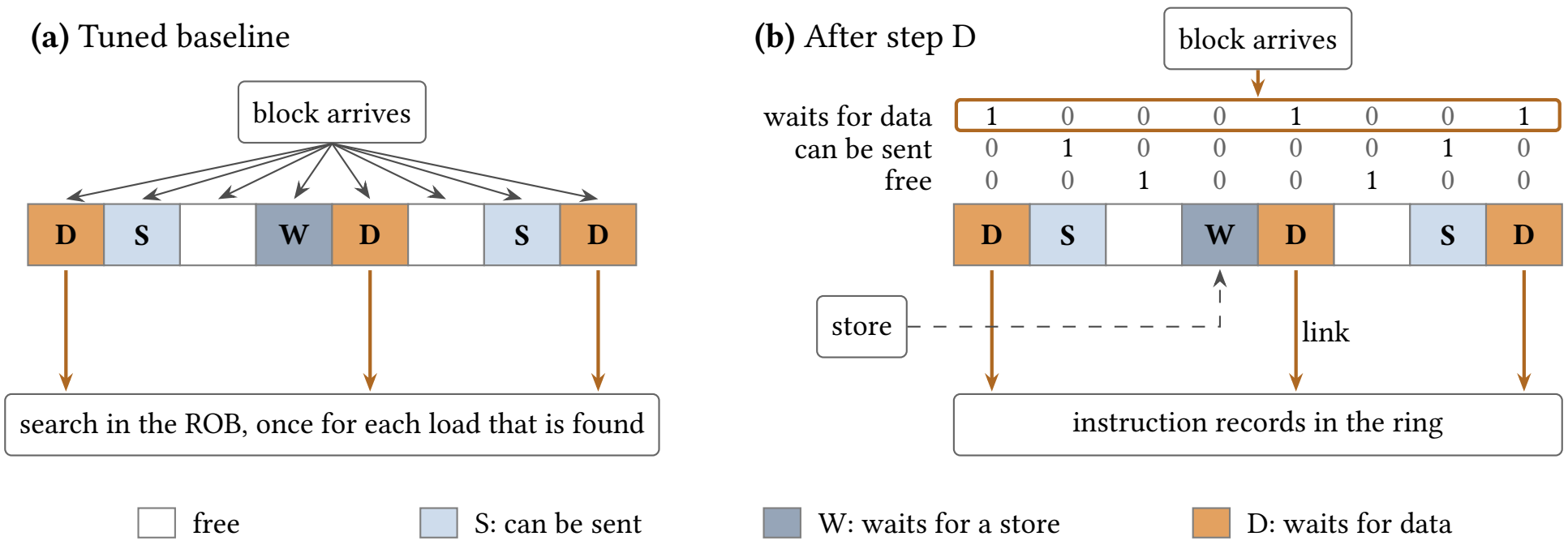
\begin{figure}[t]
\centering
\begin{tikzpicture}[font=\footnotesize,ar/.style={-{Stealth[length=1.5mm]},black!70},bx/.style={draw=black!60,rounded corners=1.5pt,fill=white,font=\scriptsize,align=center,minimum height=5mm}]
\node[anchor=west] at (-0.1,3.35) {\textbf{(a)} Tuned baseline}; \node[anchor=west] at (5.80,3.35) {\textbf{(b)} After step D};
\draw[fill=cB!75,draw=black!50] (0.00,1.50) rectangle +(0.62,0.5);\draw[fill=cA!22,draw=black!50] (0.62,1.50) rectangle +(0.62,0.5);\draw[fill=white,draw=black!50] (1.24,1.50) rectangle +(0.62,0.5);\draw[fill=cC!90,draw=black!50] (1.86,1.50) rectangle +(0.62,0.5);\draw[fill=cB!75,draw=black!50] (2.48,1.50) rectangle +(0.62,0.5);\draw[fill=white,draw=black!50] (3.10,1.50) rectangle +(0.62,0.5);\draw[fill=cA!22,draw=black!50] (3.72,1.50) rectangle +(0.62,0.5);\draw[fill=cB!75,draw=black!50] (4.34,1.50) rectangle +(0.62,0.5);
\node[font=\scriptsize\bfseries] at (0.31,1.75) {D};\node[font=\scriptsize\bfseries] at (0.93,1.75) {S};\node[font=\scriptsize\bfseries] at (2.17,1.75) {W};\node[font=\scriptsize\bfseries] at (2.79,1.75) {D};\node[font=\scriptsize\bfseries] at (4.03,1.75) {S};\node[font=\scriptsize\bfseries] at (4.65,1.75) {D};
\node[bx] (ba) at (2.48,2.75) {block arrives};
\draw[ar] (ba.south) -- (0.31,2.04);\draw[ar] (ba.south) -- (0.93,2.04);\draw[ar] (ba.south) -- (1.55,2.04);\draw[ar] (ba.south) -- (2.17,2.04);\draw[ar] (ba.south) -- (2.79,2.04);\draw[ar] (ba.south) -- (3.41,2.04);\draw[ar] (ba.south) -- (4.03,2.04);\draw[ar] (ba.south) -- (4.65,2.04);
\node[bx,minimum width=4.96cm] (ra) at (2.48,0.2) {search in the ROB, once for each load that is found};
\draw[ar,cB!80!black,thick] (0.31,1.46) -- (0.31,0.47);\draw[ar,cB!80!black,thick] (2.79,1.46) -- (2.79,0.47);\draw[ar,cB!80!black,thick] (4.65,1.46) -- (4.65,0.47);
\draw[fill=cB!75,draw=black!50] (7.55,1.50) rectangle +(0.62,0.5);\draw[fill=cA!22,draw=black!50] (8.17,1.50) rectangle +(0.62,0.5);\draw[fill=white,draw=black!50] (8.79,1.50) rectangle +(0.62,0.5);\draw[fill=cC!90,draw=black!50] (9.41,1.50) rectangle +(0.62,0.5);\draw[fill=cB!75,draw=black!50] (10.03,1.50) rectangle +(0.62,0.5);\draw[fill=white,draw=black!50] (10.65,1.50) rectangle +(0.62,0.5);\draw[fill=cA!22,draw=black!50] (11.27,1.50) rectangle +(0.62,0.5);\draw[fill=cB!75,draw=black!50] (11.89,1.50) rectangle +(0.62,0.5);
\node[font=\scriptsize\bfseries] at (7.86,1.75) {D};\node[font=\scriptsize\bfseries] at (8.48,1.75) {S};\node[font=\scriptsize\bfseries] at (9.72,1.75) {W};\node[font=\scriptsize\bfseries] at (10.34,1.75) {D};\node[font=\scriptsize\bfseries] at (11.58,1.75) {S};\node[font=\scriptsize\bfseries] at (12.20,1.75) {D};
\node[anchor=east,font=\scriptsize] at (7.50,2.72) {waits for data};\node[font=\scriptsize,text=black] at (7.86,2.72) {1};\node[font=\scriptsize,text=black!60] at (8.48,2.72) {0};\node[font=\scriptsize,text=black!60] at (9.10,2.72) {0};\node[font=\scriptsize,text=black!60] at (9.72,2.72) {0};\node[font=\scriptsize,text=black] at (10.34,2.72) {1};\node[font=\scriptsize,text=black!60] at (10.96,2.72) {0};\node[font=\scriptsize,text=black!60] at (11.58,2.72) {0};\node[font=\scriptsize,text=black] at (12.20,2.72) {1};
\node[anchor=east,font=\scriptsize] at (7.50,2.46) {can be sent};\node[font=\scriptsize,text=black!60] at (7.86,2.46) {0};\node[font=\scriptsize,text=black] at (8.48,2.46) {1};\node[font=\scriptsize,text=black!60] at (9.10,2.46) {0};\node[font=\scriptsize,text=black!60] at (9.72,2.46) {0};\node[font=\scriptsize,text=black!60] at (10.34,2.46) {0};\node[font=\scriptsize,text=black!60] at (10.96,2.46) {0};\node[font=\scriptsize,text=black] at (11.58,2.46) {1};\node[font=\scriptsize,text=black!60] at (12.20,2.46) {0};
\node[anchor=east,font=\scriptsize] at (7.50,2.20) {free};\node[font=\scriptsize,text=black!60] at (7.86,2.20) {0};\node[font=\scriptsize,text=black!60] at (8.48,2.20) {0};\node[font=\scriptsize,text=black] at (9.10,2.20) {1};\node[font=\scriptsize,text=black!60] at (9.72,2.20) {0};\node[font=\scriptsize,text=black!60] at (10.34,2.20) {0};\node[font=\scriptsize,text=black] at (10.96,2.20) {1};\node[font=\scriptsize,text=black!60] at (11.58,2.20) {0};\node[font=\scriptsize,text=black!60] at (12.20,2.20) {0};
\draw[cB!80!black,thick,rounded corners=1pt] (7.57,2.60) rectangle (12.49,2.85);
\node[bx] (bb) at (10.03,3.35) {block arrives}; \draw[ar,cB!80!black,thick] (bb.south) -- (10.03,2.87);
\node[bx,minimum width=4.96cm] (rb) at (10.03,0.2) {instruction records in the ring};
\draw[ar,cB!80!black,thick] (7.86,1.46) -- node[right,font=\scriptsize,text=black,inner sep=1pt] {} (7.86,0.47);\draw[ar,cB!80!black,thick] (10.34,1.46) -- node[right,font=\scriptsize,text=black,inner sep=1pt] {link} (10.34,0.47);\draw[ar,cB!80!black,thick] (12.20,1.46) -- node[right,font=\scriptsize,text=black,inner sep=1pt] {} (12.20,0.47);
\node[bx] (stq) at (6.80,1.0) {store}; \draw[ar,dashed] (stq.east) -| (9.72,1.47);
\foreach \x/\f/\t in {0.3/white/{free},2.6/cA!22/{S: can be sent},5.4/cC!90/{W: waits for a store},8.9/cB!75/{D: waits for data}} {\draw[fill=\f,draw=black!50] (\x+0.6,-0.72) rectangle +(0.3,0.24); \node[anchor=west,font=\scriptsize] at (\x+0.92,-0.6) {\t};}
\end{tikzpicture}
\caption{A cache block arrives, and the core looks for the loads that wait for it. The row of cells is the load queue, and the letter and the color give the state of an entry. The baseline visits every entry, and each load that it finds needs a binary search in the ROB for its instruction. After step D, one bitmap for each state names the entries to visit, and a load holds a link to its instruction. A load that waits for a store or for its address is in no bitmap. A store keeps the loads that wait for it in a list (dashed arrow).}
\label{fig:lq}
\Description{Two drawings of a load queue with eight entries. On the left, an arriving block has arrows to all eight entries, and three entries have an arrow to a search in the ROB. On the right, three rows of bits mark the entries that wait for data, can be sent, or are free. The arriving block reads only the first row, and the three marked entries are linked directly to instruction records.}
\end{figure}

\sys{} keeps three bitmaps for the load queue: entries that are free, loads that can be sent as soon as their time has come, and loads that wait for data (Figure~\ref{fig:lq}). Each event moves an entry from one set to another. A load that waits for a store or for its address is in none of the three sets. The store keeps its waiting loads in a list. When the data of the store is ready, the load takes its value from the store and completes, and its entry becomes free. A search visits only the entries of one set. For example, a block that arrives is compared only with loads that wait for data. An instruction stores the positions of its loads, and a load stores the position of its instruction, so neither has to search for the other. In the baseline, a store has a separate array of the loads that wait for it. In \sys{}, loads that wait for the same store form a linked list that starts at the store.

Most loads do not read data from a store that is still in the queue, but the simulator has to find this out for each load. A small table holds 256 counters. A store increments the counter that its address selects when it enters the queue and decrements it when it leaves. A load whose counter is zero cannot match any store and skips the search. A load whose counter is not zero searches as before, so the filter never changes the result. The bitmaps are read in the order of the queue positions, as in the baseline, so the same loads are sent in each cycle.

\subsection{Step E: Sleeping Units}
\label{sec:sleep}
After four steps, an update with work touches little more than the state that changes. The last step removes idle updates. The idea itself is well known (Section~\ref{sec:related}). A unit that makes no progress in a cycle, with the same inputs, makes no progress in the next cycle either. It has reached a fixed point, and only two things can change that: an event at a known future time, such as the end of a latency, or a message from another unit.

When an update returns without progress and without any other change of state, the unit computes the earliest time at which one of its own events is due. It sleeps until then. A channel wakes the unit when a request or a response arrives, and also when space becomes free in a queue that was full. If all units sleep, the main loop advances the clock to the earliest wake-up time in a single step.

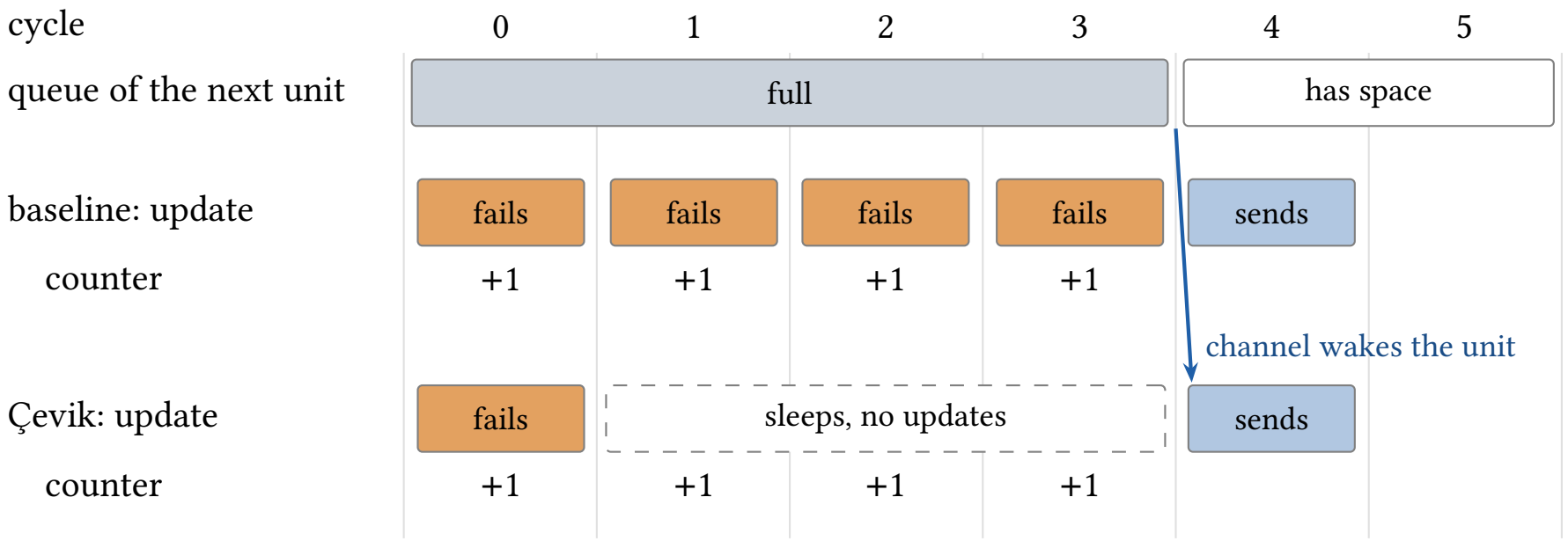
\begin{figure}[t]
\centering
\begin{tikzpicture}[font=\footnotesize,ar/.style={-{Stealth[length=1.5mm]},black!70},up/.style={draw=black!50,rounded corners=1pt,minimum height=5mm,minimum width=12.5mm,font=\scriptsize,inner sep=1pt}]
\node[anchor=west] at (0,3.95) {cycle};\node at (3.83,3.95) {0};\node at (5.28,3.95) {1};\node at (6.72,3.95) {2};\node at (8.18,3.95) {3};\node at (9.62,3.95) {4};\node at (11.07,3.95) {5};
\draw[black!12] (3.10,0.1) -- (3.10,3.75);\draw[black!12] (4.55,0.1) -- (4.55,3.75);\draw[black!12] (6.00,0.1) -- (6.00,3.75);\draw[black!12] (7.45,0.1) -- (7.45,3.75);\draw[black!12] (8.90,0.1) -- (8.90,3.75);\draw[black!12] (10.35,0.1) -- (10.35,3.75);\draw[black!12] (11.80,0.1) -- (11.80,3.75);
\node[anchor=west] at (0,3.45) {queue of the next unit};\node[up,fill=cC!45,minimum width=5.68cm] at (6.00,3.45) {full}; \node[up,fill=white,minimum width=2.78cm] at (10.35,3.45) {has space};
\node[anchor=west] at (0,2.55) {baseline: update}; \node[anchor=west] at (0,2.05) {\quad counter};\node[up,fill=cB!75] at (3.83,2.55) {fails};\node at (3.83,2.05) {$+1$};\node[up,fill=cB!75] at (5.28,2.55) {fails};\node at (5.28,2.05) {$+1$};\node[up,fill=cB!75] at (6.72,2.55) {fails};\node at (6.72,2.05) {$+1$};\node[up,fill=cB!75] at (8.18,2.55) {fails};\node at (8.18,2.05) {$+1$};\node[up,fill=cA!35] at (9.62,2.55) {sends};
\node[anchor=west] at (0,1.0) {\sys{}: update}; \node[anchor=west] at (0,0.5) {\quad counter};\node[up,fill=cB!75] at (3.83,1.0) {fails}; \node at (3.83,0.5) {$+1$};\node[up,dashed,fill=white,minimum width=4.20cm] (sl) at (6.72,1.0) {sleeps, no updates};\node at (5.28,0.5) {$+1$};\node at (6.72,0.5) {$+1$};\node at (8.18,0.5) {$+1$};\node[up,fill=cA!35] (w) at (9.62,1.0) {sends};
\draw[ar,cA,thick] (8.90,3.18) -- (9.02,1.27);\node[anchor=west,font=\scriptsize,text=cA!80!black] at (9.00,1.55) {channel wakes the unit};
\end{tikzpicture}
\caption{Sleeping with identical statistics. A unit wants to send a request, but the queue of the next unit is full, and ChampSim counts each attempt that fails. The baseline tries again in every cycle. In \sys{}, the unit sleeps after the first attempt, and the main loop increases the counter without an update. The channel wakes the unit when the queue has space. The counter has the same value in both versions in every cycle, and the request leaves in the same cycle.}
\label{fig:sleep}
\Description{A time line of cycles 0 to 5. The queue is full in cycles 0 to 3. The baseline fails and counts once in each of these cycles and sends in cycle 4. In the new version, the unit fails and counts once in cycle 0, sleeps in cycles 1 to 3 while the counter still increases by one in each cycle, is woken in cycle 4 and sends.}
\end{figure}

Identical output also requires care with everything that a skipped update would have changed. Statistics are one example. A unit whose request meets a full queue tries again in every cycle, and ChampSim counts each attempt. A sleeping unit therefore remembers which counters its update would have increased. In each cycle, the main loop compares the wake-up time of the unit with the clock. If the unit still sleeps, the main loop increases these counters and does not call the update (Figure~\ref{fig:sleep}). A module that reads such a counter thus sees the same value as in the original. Only when all units sleep, and no module runs, are the skipped cycles added in one step. The order of events is another example. ChampSim lets a cache serve the units above it in a rotating order, which advances even in cycles without work. The unit applies the same rotation for the skipped cycles. Finally, ChampSim calls the per-cycle function of a prefetcher at the end of each cache update. A cache whose prefetcher has just issued a request stays awake, even if the update made no other progress.

\subsection{The Contract with User Modules}
\label{sec:contract}
The five steps rely on knowledge about the code: which function reads which state, and which event can enable which action. This knowledge is available for the units of the simulator. It is not available for modules, which are the part that users write and change. A sleeping cache must not skip a prefetcher that counts cycles, and the copy of the tags must not become stale when a replacement policy writes to a block. We therefore need rules that a module author can understand, and the default has to be safe for authors who do not know the rules.

\textbf{Safe by default.} A module that says nothing gets the old behavior. The simulator calls the per-cycle function of its prefetcher in every cycle, even if the cache itself sleeps, and it calls its branch predictor for every instruction. A unit of an unknown type, such as a core written by a user, never sleeps, and the units connected to it do not rely on being woken by it.

\textbf{Three promises.} A module can make a promise to gain speed. A prefetcher can state that its per-cycle function has no work until the cache next calls one of its other functions. A prefetcher that plans to act at a certain time must not make this promise while such a time is pending. A replacement policy can state that it does not write to the blocks when it selects a victim. Without this promise, the cache reads the tags of the set again after each selection. A branch predictor can state that it ignores instructions that are not branches. User code that observes the core then sees no prediction for these instructions. This last promise is also part of the tuned baseline. Each promise is one function that returns true if the module makes the promise. A prefetcher can change its answer during the run. The simulator asks a replacement policy and a branch predictor only once, when it is built, so their promises must hold for the whole run. The modules that come with ChampSim make these promises where they hold.

\textbf{Detection of direct writes.} A cache gives its modules access to its array of blocks. \sys{} distinguishes between access for reading and access for writing. As soon as a module obtains write access, the cache copies the tags of a set again from the blocks before every lookup in this set. This makes the cache slower but keeps the output correct, and it needs no action from the module author.

\textbf{Shadow mode.} A module author can make a wrong promise, and our own reasoning about the units can be wrong as well. \sys{} therefore has a \emph{shadow mode}, which a user enables with an environment variable. In this mode a sleeping unit is updated anyway. If the update makes progress, changes the wake-up time, or changes whether the unit has counters to increase, the sleep was not justified, and the simulator reports the unit and the cycle. A request that a prefetcher issues from its per-cycle function is not reported, as long as the prefetcher has not promised to be without work. The simulator also asks each prefetcher in every cycle whether its promise still holds, and it reports a promise that is withdrawn while the cache sleeps. The copy of the tags is checked in the same way at every lookup. The output in shadow mode does not depend on any sleep decision. The mode checks the cycles that occur in the run, and it has two limits. It checks whether a sleeping unit has counters to increase, but not by how much. It also updates the units in every cycle, so the step that advances the clock over many cycles is not used. The comparisons of the normal output with the original in Section~\ref{sec:correct} cover both. The mode also cannot see the internal state of a module. If the per-cycle function of a prefetcher changes only the state of the prefetcher, and the prefetcher wrongly promises to have no work, the shadow mode reports nothing. The function is called in every cycle in shadow mode, however, so the output is correct there and differs from the output of a normal run. We therefore recommend a short run in both modes for each new module, and a comparison of the two outputs. The promise of a branch predictor has nothing to do with sleeping, and its author checks it by comparing the output with and without the promise. A module that is derived from another module as a C++ class inherits its promises, so its author has to check that they still hold.

Two patterns escape the default rules. A module can obtain a pointer to a block for reading, keep it, and write to the block at an arbitrary later time after it removes the write protection with a C++ cast. The cache does not see this write. The shadow mode reports it, because the tags no longer agree with the blocks. A module can also obtain a reference to a queue of a channel and write to the queue without calling the channel. The channel then does not wake the unit that reads the queue. The shadow mode reports the work that this unit misses.

\section{Keeping the Output Identical}
\label{sec:correct}
We call two runs identical if their text output and their statistics files are equal in every byte, after we remove the elapsed time that the text output reports. This includes every counter that ChampSim prints, not only the number of cycles. Some internal counters, such as the number of times a read queue was full, are never printed, and we do not compare them. The definition is strict on purpose. Two versions can agree on the number of cycles of one program and still differ in a way that another program makes visible.

We cannot prove that the two programs are equivalent. We test them instead. Table~\ref{tab:tests} lists the comparisons with the original.

\begin{table}[t]
\caption{Tests for identical output. Each pair is one run of a new version and one run of the original ChampSim with the same input.}
\label{tab:tests}
\small
\begin{tabular}{@{}p{69mm}lr@{}}
\toprule
Test & Versions & Identical pairs\\
\midrule
14 configurations, two traces & All steps and orders & \nCheckSteps{} of \nCheckSteps\\
14 configurations, two traces & \nCheckVariantsN{} variants described in the text & \nCheckVariants{} of \nCheckVariants\\
14 configurations, two traces, shadow mode & All orders with step E & \nCheckShadow{} of \nCheckShadow\\
The 12 configurations of our sweep, nine traces, usual length & \sys & \nCheckSweep{} of \nCheckSweep\\
Base configuration, nine traces, 120 million instructions & \sys & \nCheckLong{} of \nCheckLong\\
4 and 8 cores, two configurations, six workloads each, usual length & \sys & \nCheckMultiMain{} of \nCheckMultiMain\\
1, 2, 4 and 8 cores, two configurations, six workloads each, short & Tuned, +D, \sys & \nCheckMulti{} of \nCheckMulti\\
\nFuzzConf{} random configurations with 1 to 4 cores and test modules, with and without shadow mode & \sys & \nCheckFuzz{} of \nCheckFuzz\\
A replacement policy that writes to cache blocks, at three cache levels, two traces, with and without shadow mode & \sys & \nCheckAdv{} of \nCheckAdv\\
Two prefetchers that issue requests by themselves and give a correct promise, at three cache levels, two traces, with and without shadow mode & \sys & \nCheckPromise{} of \nCheckPromise\\
Modules whose promises are removed (Section~\ref{sec:sens}), two traces & Tuned, \sys & \nCheckSilent{} of \nCheckSilent\\
\bottomrule
\end{tabular}
\end{table}

\textbf{Every step.} We compare all intermediate versions, including those of the other orders, with the original for the 12 configurations of our sweep and for two configurations with complex prefetchers. These runs use mcf and xalancbmk, with 0.2 million instructions of warm-up and 0.6 million instructions of measurement. A version that fails is not measured. The variants in Table~\ref{tab:tests} are the default build of \sys, the two versions with a single structure undone and the four versions with early returns (Section~\ref{sec:steps}), and one relinked binary of the tuned baseline and of each step. We compare \sys{} with the original also in the experiments that we report: in all 108 runs of the sweep, in the long runs of Section~\ref{sec:sens}, and in the runs with four and eight cores. In addition, our measurement scripts compare the output of all versions in every run of Section~\ref{sec:results} and find no difference. The output of every step in the sweep is therefore the same as that of \sys{}, which equals the original.

\textbf{Several cores.} With more than one core, the units compete for the last-level cache and the memory controller. A single request that arrives one cycle early can change the results of all cores. The short runs in Table~\ref{tab:tests} use 0.1 million instructions of warm-up and 0.4 million instructions of measurement per core.

\textbf{Random configurations.} A generator draws a configuration at random. It selects the sizes of the main buffers of the core, the caches and the memory controller, the widths and latencies of the pipeline stages, the clock frequencies of the cores and of the last-level cache, the prefetchers, the replacement policies and the branch predictor. Small and unusual values are chosen often, because they create full queues and rare orders of events. The traces are short sections of randomly chosen real traces, with 15,000 or 60,000 instructions. In some runs the simulator reaches the end of the trace. The original finishes all of these runs without an error, so we do not compare runs that it aborts. The programs for these tests contain our test modules and are built with \code{-O2} and without a profile. The comparisons in the sweep cover the programs that we measure.

\textbf{Test modules.} We write modules that break assumptions a developer may make without noticing. One replacement policy invalidates blocks by writing to them directly. One branch predictor uses the current cycle as an input. One prefetcher decides from the current cycle and from the fill levels of the queues of its own cache and of the next one. Two further prefetchers issue requests from their per-cycle function, at fixed cycles or a few cycles after an access. All of them take part in the random tests. The prefetcher that acts a few cycles after an access revealed an error in an earlier version of step~E: the cache fell asleep in the cycle in which the prefetcher issued its last request, and the request stayed in the queue. No module of ChampSim triggers this error. Modules written against the assumptions of the new code are therefore necessary, in addition to runs with the existing ones.

\textbf{Wrong promises.} We also test whether the shadow mode detects a wrong promise. Two variants of the prefetcher that acts at fixed cycles promise to be without work although such a cycle is pending. One of them considers only the current cycle, and the other only the next one. In each of \nPromiseWrong{} runs, at three cache levels and with two traces, the normal output differs from the original, the shadow mode reports the cache, and the output in shadow mode is identical to the original. A third prefetcher counts cycles in its own state and wrongly promises to have no work. As expected, the shadow mode does not report it, but the output of the normal run differs from the output in shadow mode, which is identical to the original. For the correct promises, the shadow mode reports nothing, and the two outputs are the same.

\textbf{Memory checks and unit tests.} We also run 60 of the random configurations with the address and undefined-behavior sanitizers of the compiler. They report no invalid memory access. Their only message concerns the prefetcher SPP of ChampSim, which we did not change: it shifts a negative number to the left, which C++17 leaves undefined and GCC defines. We run the unit tests of ChampSim as well. Of its 102 test files, 14 access internal queues that no longer exist and do not compile. In the other files, 630 of 631 tests pass. The remaining test writes directly to a queue of the DRAM controller, and it passes when the request arrives through the channel.

The random tests also show a limit of the original program. The SPP module that comes with ChampSim accesses memory outside an array if the cache has few MSHRs, and the output can then depend on the memory allocator and the compiler. The random tests exclude this combination, since the original has no defined output for it. The configuration with SPP that we measure in Section~\ref{sec:sens} has enough MSHRs to avoid it. An earlier correction covers only a part of this error, and we submitted a correction of the rest, and of the shift mentioned above, to the developers.

\sys{} has five restrictions. A cache can have at most 64 units above it, because their set has to fit into one machine word. The load queue and the store queue can have at most 65,534 entries each, because positions in them take 16 bits. User-written channel types are not supported. Code that accesses the internal queues of the core or the lists of outstanding misses of a cache by name has to be adapted, because they no longer exist in this form. The queues of the channels and the array of cache blocks have their own types instead of those of the C++ library. They offer the functions that the modules of ChampSim use, but a module that names the library type has to be adapted.

\section{Methodology}
\label{sec:method}
\subsection{Tuned Baseline}
\label{sec:baseline}
The \emph{original} in this paper is revision \code{56f0d18b} of the development branch, the newest code of ChampSim when we started. The latest numbered release, 2026-04, is seven months older. Since then, the developers of ChampSim have corrected details of the processor model, for example in the instruction scheduler and in the tag check of the caches. The release therefore reports slightly different cycle counts for the same configuration. We use the newer code because it contains these corrections. All other versions in this paper, from the tuned baseline to \sys, simulate exactly the model of the original. Only the release differs, and we use it for a single comparison of speed in Section~\ref{sec:ladder}.

If the baseline contains mistakes that are simple to correct, their correction appears as a merit of the new design. We therefore start from the newest code of ChampSim, collect the improvements that we find and that do not require a reorganization of the simulator, and apply them. This version is the \emph{tuned baseline}. The border between a simple correction and a step is a judgment. The address filter for stores in step~D, for example, takes only a few lines of code. Moving it into the baseline would shift its gain from the step to the baseline, but it would not change the speed of \sys{} relative to the original. The tuned baseline contains the following changes.
\begin{itemize}
\item The trace reader constructs each instruction directly in its final place. Records are passed by reference where the original copies them, and short lists inside a record are arrays of fixed size instead of allocated memory.
\item Addresses take 8 instead of 16 bytes.
\item Queues are contiguous arrays with a moving start, and the ROB is a ring buffer. The original uses the double-ended queue of the C++ standard library, \code{std::deque}, which stores its elements in separately allocated chunks of 512 bytes. With instruction records of \nSzInstr{} bytes, a chunk holds only three of them, and every step from one instruction to the next has to check for the end of a chunk. The new queues offer the same functions, and the code that uses them does not change.
\item A unit with empty queues returns at once.
\item The core keeps sorted lists of ready and finished instructions and, for each register, an array of the instructions that wait for it. It does not search the ROB in every cycle.
\item The core remembers the first instruction that is not yet scheduled, and it walks over the load queue only if the queue contains a load that still has to be sent and does not wait for a store.
\item The branch predictor is called only for branches if the predictor allows it.
\item The DRAM controller computes the bank of a request once, when the request arrives, and not in every comparison. It keeps the counts of waiting reads and writes, and it searches for the next request only when a queue, a bank or the data bus has changed since the last search.
\item The main loop calls units directly, and the counters remember the position of their last access.
\end{itemize}
The \emph{optimized build} uses GCC 13.3 with \code{-O3}, \code{-march=native}, link-time optimization and profile-guided optimization, and runs with the memory allocator tcmalloc. We add \code{-ffp-contract=off} and \code{-frounding-math}, which keep the compiler from changing the rounding of floating-point numbers. The \emph{default build} uses the makefile of ChampSim, whose optimization level is \code{-O3}, and the standard allocator. All results use the optimized build unless we say otherwise. In the versions before step~E, a compile-time option removes the decision to sleep and the check of the wake-up time. The calls that wake a unit when a message arrives stay in the channels and in the memory controller, so their cost is part of the earlier steps. Each version gets its own profile, collected with the same training runs on four traces that we do not use in the evaluation. Three of them are other sections of mcf, gcc and leela.

\subsection{Traces and Configurations}
We use nine traces of SPEC CPU 2017 programs, one per program, from the set that is commonly used with ChampSim. They cover programs that wait mainly for memory (mcf, lbm, fotonik3d, omnetpp), programs with many mispredicted branches (leela, xz) and a program that mostly computes (exchange2). The other two, gcc and xalancbmk, have the largest shares of idle updates (Figure~\ref{fig:idle}). Each run simulates 0.5 million instructions to warm up the caches and then 2 million instructions, unless stated otherwise. Section~\ref{sec:sens} reports runs of all nine traces that are 48 times as long.

Table~\ref{tab:config} lists the base configuration, which is the sample configuration that comes with ChampSim, without its prefetcher. Most studies run a program many times with small changes. Our main experiment therefore is a \emph{sweep}: each trace runs with 12 configurations, and we measure the total time. The first one is the base configuration. Five add simple prefetchers: a stride prefetcher in L1D, a next-line prefetcher in L1D, the same two in L2, and a stride prefetcher in L1D together with a next-line prefetcher in L2. Three replace the LRU policy of the last-level cache by static or dynamic re-reference interval prediction (SRRIP, DRRIP)~\cite{jaleel2010rrip} or by SHiP~\cite{wu2011ship}. One has a larger core, with 512 ROB, 192 LQ, 114 SQ and 205 scheduler entries and 300 instead of 128 registers. One has caches of twice the size, with 1\,MB of L2 and 4\,MB of LLC. The last one has faster memory, with 6400\,MT/s and two channels.

\begin{table}[t]
\caption{Base configuration of the simulated processor.}
\label{tab:config}
\small
\begin{tabular}{@{}lp{100mm}@{}}
\toprule
Core & 4\,GHz, 6 instructions per cycle fetched, decoded and dispatched, 4 executed, 5 retired; 352-entry ROB, 128-entry LQ, 72-entry SQ; hashed perceptron branch predictor\\
L1I, L1D & 32\,KB, 8 ways, 8 MSHRs; 48\,KB, 12 ways, 16 MSHRs\\
L2, LLC & 512\,KB, 8 ways, 32 MSHRs; 2\,MB, 16 ways, 64 MSHRs; LRU replacement\\
DRAM & one channel, 3200 MT/s\\
\bottomrule
\end{tabular}
\end{table}

\subsection{Measurement}
The host is an Intel Core Ultra 7 270K Plus with Linux 6.6 under WSL~2. The simulator is a sequential program and runs on one core. We measure the processor time of the process, which includes starting the program, reading and decompressing the trace, and the warm-up. When we report instructions per second, we count the instructions of the warm-up as well. The host is shared with other jobs, so we take four precautions. A lock ensures that only one measurement runs at a time. A measurement starts only when the other jobs leave at least six processors free, and it runs on the least busy one. If the elapsed time of a run exceeds its processor time by more than 5\% and 0.1 seconds, another job has used the same processor, and we repeat the run. For a given trace and round, all versions run one after the other on the same processor, and their order changes from round to round. The host has two types of cores, and the virtual machine does not report which one it uses. A change of the core type between two versions of one round would appear as a difference between rounds, which we report below.

We repeat each measurement in ten rounds and use the median time of each version. Some experiments take much longer and have fewer rounds: three for the sweep, for the multicore runs of Section~\ref{sec:multi}, for the comparison of code layouts and for the comparison with the release, five for the time spent in idle updates, and one for the long runs of Section~\ref{sec:sens}. We give a 95\% confidence interval in square brackets. We compute it with the bootstrap method: we draw as many rounds as we measured, with replacement, for each trace, compute the average speedup from the medians, and repeat this 10,000 times. With only three rounds, the interval is an indication and not an exact statement. The interval describes the uncertainty of the time measurement for our nine traces. It does not include the effect of the code layout, which we measure separately in Section~\ref{sec:results}. It also does not describe how the speedup varies over other programs, for which the range over the traces is the better guide.

The speedup of \sys{} computed from each round alone is between \nRoundOneLo{} and \nRoundOneHi{} in the base configuration and between \nRoundSweepLo{} and \nRoundSweepHi{} in the sweep. For a single step on a single trace of the sweep, one round differs from the reported value by \nDevTraceMed\% in the median and by less than \nDevTraceQ\% in nine of ten cases, with a largest difference of \nDevTraceMax\%. To see how much the results depend on the time at which we measure, we repeat the experiments of Table~\ref{tab:ladder} and of the base configuration in Figure~\ref{fig:steps} in a second session, with five rounds. It gives \nAgainTotal{} for all steps, and \nAgainA, \nAgainB, \nAgainC, \nAgainD{} and \nAgainE{} for steps A to E. No factor differs by more than \nAgainDev\% from the first session.

We report the ratio of two run times, and we average ratios over traces with the geometric mean. In the text, numbers in parentheses give the smallest and the largest value over the traces. We divide the total gain among the steps in two ways. The first way uses the logarithm of the factors, whose sum is the logarithm of the total. The second way uses the run time that a step saves. We divide the run times of each trace by the time of the tuned baseline, average them over the traces, and report the part of the total saving that belongs to each step. The first share answers how much faster a step makes the program it is applied to. The second share answers where the time of the baseline went.

\section{Results}
\label{sec:results}
\subsection{Overall Speed}
\label{sec:ladder}
Table~\ref{tab:ladder} compares \sys{} with the original simulator and with the tuned baseline in the base configuration. The original ChampSim simulates \nKipsOrig{} thousand instructions per second. Compiler optimizations and a faster memory allocator bring this to \nKipsOrigPgo{} thousand, the simple corrections to \nKipsTuned{} thousand, and \sys{} to \nKipsCevik{} thousand. A user who only replaces the source code and compiles it with the default options gains a factor of \nOrigSame{} \rng{OrigSame}.

\begin{table}[t]
\caption{From the original ChampSim to \sys{} in the base configuration. Speed is the geometric mean over nine traces. The ranges are over traces. The factors of the rows +A to +D come from the session of Figure~\ref{fig:steps}, and their speeds are the speed of the tuned baseline times the factors of that figure. All other rows were measured together in another session.}
\label{tab:ladder}
\small
\begin{tabular}{@{}lrr@{}}
\toprule
Version & \shortstack[r]{Thousand instructions\\per second} & \shortstack[r]{\sys{} is faster by\\a factor of}\\
\midrule
Original, default build (\code{-O3}) & \nKipsOrig & \nOrigAll{} \rng{OrigAll}\\
Original, optimized build & \nKipsOrigPgo & \nOrigCode{} \rng{OrigCode}\\
Tuned baseline with C++ library queues, optimized build & \nKipsTunedLib & \nLadderLib{} \rng{LadderLib}\\
Tuned baseline, optimized build & \nKipsTuned & \nLadderTotal{} \rng{LadderTotal}\\
\quad +A: Messages & \nKipsAfterA & \nAfterA{} \rng{AfterA}\\
\quad +B: Cache queues & \nKipsAfterB & \nAfterB{} \rng{AfterB}\\
\quad +C: Instruction ring & \nKipsAfterC & \nAfterC{} \rng{AfterC}\\
\quad +D: Load and store queues & \nKipsAfterD & \nAfterD{} \rng{AfterD}\\
\quad +E: Sleeping (this is \sys) & \nKipsCevik & 1\\
\midrule
\sys, default build (\code{-O3}) & \nKipsCevikPlain & \nLadderFlagsC{} \rng{LadderFlagsC}\\
\bottomrule
\end{tabular}
\end{table}

A large part of the factor over the original version comes from simple corrections, and the queues stand out among them. Within the tuned baseline, contiguous queues in place of \code{std::deque}, with no other change, give a factor of \nLibQueue{} \rng{LibQueue}. In the same configuration, only one step in one position gives clearly more: sleeping, with \nStepMaxOne{} after the new load and store queues and before the ring. A study that left \code{std::deque} in its baseline would credit the gain to its own design, because a new design rarely keeps the old containers. All following results use the tuned baseline.

Many users run the numbered release 2026-04 instead of the development branch. We measured it in a separate session together with the original and \sys{}. In the default build, the release and the original are almost equally fast, with a ratio of \nRelOrig{} and a confidence interval of \ci{RelOrig}. In the optimized build, the release is slightly slower than the original, with a ratio of \nRelOrigOpt{} \rng{RelOrigOpt}. \sys{} is \nRelAll{} times as fast as the default build of the release \rng{RelAll} and \nRelOpt{} times as fast as its optimized build \rng{RelOpt}. The choice of the newer code as the original thus does not create the gain. The model of the release differs slightly (Section~\ref{sec:baseline}), so this is a comparison of speed only.

Figure~\ref{fig:traces} shows the result for each trace. In the sweep, \sys{} is \nTotalSweep{} times as fast as the tuned baseline \rng{TotalSweep}, with a confidence interval of \ci{TotalSweep}. The gain is largest for fotonik3d, xalancbmk and gcc, and smallest for leela and xz. Without sleeping, the gains lie closer together, between \nNoSleepSweepLo{} and \nNoSleepSweepHi. For gcc and xalancbmk, sleeping makes the difference: without it, their gains are not above the average of \nNoSleepSweep.

\begin{figure}[t]
\centering
\begin{tikzpicture}[font=\footnotesize]
\begin{axis}[at={(0,0)},anchor=south west,scale only axis,width=11.20cm,height=38mm,ybar,bar width=18pt,bar shift=0pt,xmin=0.5,xmax=10.5,ymode=log,log origin=infty,point meta=rawy,ymin=1,ymax=3.6,ylabel={speedup over tuned (log)},xtick=\empty,ytick={1,1.5,2,2.5,3},yticklabels={1,1.5,2,2.5,3},minor y tick num=0,y tick label style={font=\footnotesize},label style={font=\footnotesize},ymajorgrids,grid style={black!12},axis line style={black!50},tick style={black!50},every node near coord/.append style={font=\footnotesize,/pgf/number format/precision=2,/pgf/number format/fixed,/pgf/number format/fixed zerofill}]
\addplot[fill=sE,draw=white,line width=.5pt,nodes near coords] table[x=x,y=v7] {uretilen/izadim.dat};
\addplot[fill=sD,draw=white,line width=.5pt] table[x=x,y=v6] {uretilen/izadim.dat};
\addplot[fill=sC,draw=white,line width=.5pt] table[x=x,y=v5] {uretilen/izadim.dat};
\addplot[fill=sB,draw=white,line width=.5pt] table[x=x,y=v4] {uretilen/izadim.dat};
\addplot[fill=sA,draw=white,line width=.5pt] table[x=x,y=v3] {uretilen/izadim.dat};
\end{axis}
\node[font=\scriptsize] at (0.560,-0.26) {exchange2\strut};\node[font=\scriptsize] at (1.680,-0.26) {fotonik3d\strut};\node[font=\scriptsize] at (2.800,-0.26) {gcc\strut};\node[font=\scriptsize] at (3.920,-0.26) {lbm\strut};\node[font=\scriptsize] at (5.040,-0.26) {leela\strut};\node[font=\scriptsize] at (6.160,-0.26) {mcf\strut};\node[font=\scriptsize] at (7.280,-0.26) {omnetpp\strut};\node[font=\scriptsize] at (8.400,-0.26) {xalancbmk\strut};\node[font=\scriptsize] at (9.520,-0.26) {xz\strut};\node[font=\scriptsize] at (10.640,-0.26) {geomean\strut};
\draw[black!50] (-2.6,-0.5) -- (11.20,-0.5);
\fill[sA] (-2.55,-0.83) rectangle +(0.22,0.18);\node[anchor=west] at (-2.32,-0.74) {+A: Messages\strut};\node at (0.560,-0.74) {\nIzAA};\node at (1.680,-0.74) {\nIzAB};\node at (2.800,-0.74) {\nIzAC};\node at (3.920,-0.74) {\nIzAD};\node at (5.040,-0.74) {\nIzAE};\node at (6.160,-0.74) {\nIzAF};\node at (7.280,-0.74) {\nIzAG};\node at (8.400,-0.74) {\nIzAH};\node at (9.520,-0.74) {\nIzAI};\node at (10.640,-0.74) {\nIzAJ};
\fill[sB] (-2.55,-1.18) rectangle +(0.22,0.18);\node[anchor=west] at (-2.32,-1.09) {+B: Cache queues\strut};\node at (0.560,-1.09) {\nIzBA};\node at (1.680,-1.09) {\nIzBB};\node at (2.800,-1.09) {\nIzBC};\node at (3.920,-1.09) {\nIzBD};\node at (5.040,-1.09) {\nIzBE};\node at (6.160,-1.09) {\nIzBF};\node at (7.280,-1.09) {\nIzBG};\node at (8.400,-1.09) {\nIzBH};\node at (9.520,-1.09) {\nIzBI};\node at (10.640,-1.09) {\nIzBJ};
\fill[sC] (-2.55,-1.53) rectangle +(0.22,0.18);\node[anchor=west] at (-2.32,-1.44) {+C: Instruction ring\strut};\node at (0.560,-1.44) {\nIzCA};\node at (1.680,-1.44) {\nIzCB};\node at (2.800,-1.44) {\nIzCC};\node at (3.920,-1.44) {\nIzCD};\node at (5.040,-1.44) {\nIzCE};\node at (6.160,-1.44) {\nIzCF};\node at (7.280,-1.44) {\nIzCG};\node at (8.400,-1.44) {\nIzCH};\node at (9.520,-1.44) {\nIzCI};\node at (10.640,-1.44) {\nIzCJ};
\fill[sD] (-2.55,-1.88) rectangle +(0.22,0.18);\node[anchor=west] at (-2.32,-1.79) {+D: LQ and SQ\strut};\node at (0.560,-1.79) {\nIzDA};\node at (1.680,-1.79) {\nIzDB};\node at (2.800,-1.79) {\nIzDC};\node at (3.920,-1.79) {\nIzDD};\node at (5.040,-1.79) {\nIzDE};\node at (6.160,-1.79) {\nIzDF};\node at (7.280,-1.79) {\nIzDG};\node at (8.400,-1.79) {\nIzDH};\node at (9.520,-1.79) {\nIzDI};\node at (10.640,-1.79) {\nIzDJ};
\fill[sE] (-2.55,-2.23) rectangle +(0.22,0.18);\node[anchor=west] at (-2.32,-2.14) {+E: Sleeping\strut};\node at (0.560,-2.14) {\nIzEA};\node at (1.680,-2.14) {\nIzEB};\node at (2.800,-2.14) {\nIzEC};\node at (3.920,-2.14) {\nIzED};\node at (5.040,-2.14) {\nIzEE};\node at (6.160,-2.14) {\nIzEF};\node at (7.280,-2.14) {\nIzEG};\node at (8.400,-2.14) {\nIzEH};\node at (9.520,-2.14) {\nIzEI};\node at (10.640,-2.14) {\nIzEJ};
\draw[black!50] (-2.6,-2.4) -- (11.20,-2.4);
\end{tikzpicture}
\caption{Speedup over the tuned baseline for each trace and their geometric mean, in the sweep of 12 configurations. The bars start at the speed of the tuned baseline (1), and the colored parts show what steps A to E add one after the other. The axis is logarithmic, so equal factors have equal heights. The number on a bar is the speedup of \sys{}. The part of step A is too small to be visible for most traces, and a factor below 1 means that a step makes a trace slower. The rows below the bars give the speedup of each step over the version before it.}
\label{fig:traces}
\Description{Stacked bar chart with one bar for each of nine traces and the geometric mean. The parts of steps C, D and E are the largest. The whole bars end between \nTotalSweepLo{} and \nTotalSweepHi. A table aligned below the bars gives the speedup of each step for each trace.}
\end{figure}

\subsection{Contribution of Each Step}
\label{sec:steps}
Figure~\ref{fig:steps} divides the gain among the five steps. Each step multiplies the speed that the earlier steps have reached.

\begin{figure}[t]
\centering
\begin{tikzpicture}[font=\footnotesize]
\begin{axis}[at={(0,0)},anchor=south west,scale only axis,width=9.450cm,height=36mm,ybar,bar width=27pt,bar shift=0pt,xmin=1.5,xmax=7.5,ymode=log,log origin=infty,point meta=rawy,ymin=1,ymax=2.9,ylabel={speedup over tuned (log)},xtick=\empty,ytick={1,1.5,2,2.5},yticklabels={1,1.5,2,2.5},y tick label style={font=\footnotesize},label style={font=\footnotesize},ymajorgrids,grid style={black!12},axis line style={black!50},tick style={black!50},legend style={at={(0.019,0.97)},anchor=north west,draw=none,fill=none,legend cell align=left,font=\footnotesize},every node near coord/.append style={font=\footnotesize,/pgf/number format/precision=2,/pgf/number format/fixed,/pgf/number format/fixed zerofill}]
\addplot[fill=sA,draw=none,nodes near coords,point meta=explicit,restrict x to domain=3:3] table[x=i,y expr={max(1.0001,\thisrow{pay12})},meta=pay12] {uretilen/basamak.dat};
\addplot[fill=sB,draw=none,nodes near coords,restrict x to domain=4:4] table[x=i,y=pay12] {uretilen/basamak.dat};
\addplot[fill=sC,draw=none,nodes near coords,restrict x to domain=5:5] table[x=i,y=pay12] {uretilen/basamak.dat};
\addplot[fill=sD,draw=none,nodes near coords,restrict x to domain=6:6] table[x=i,y=pay12] {uretilen/basamak.dat};
\addplot[fill=sE,draw=none,nodes near coords,restrict x to domain=7:7] table[x=i,y=pay12] {uretilen/basamak.dat};
\addplot[fill=s0,draw=none,nodes near coords,restrict x to domain=2:2] table[x=i,y=pay12] {uretilen/basamak.dat};
\addplot[fill=s0,draw=none] table[x expr=\thisrow{i}+1,y=pay12] {uretilen/basamak.dat};
\end{axis}
\node at (0.787,-0.30) {\footnotesize Tuned};\node at (2.362,-0.30) {\footnotesize\textbf{+A}};\node at (3.937,-0.30) {\footnotesize\textbf{+B}};\node at (5.512,-0.30) {\footnotesize\textbf{+C}};\node at (7.087,-0.30) {\footnotesize\textbf{+D}};\node at (8.662,-0.30) {\footnotesize\textbf{+E}};\node at (10.159,-0.30) {\footnotesize All steps};
\node[align=center,font=\scriptsize] at (2.362,-0.80) {Messages\\\strut};\node[align=center,font=\scriptsize] at (3.937,-0.80) {Cache\\queues\strut};\node[align=center,font=\scriptsize] at (5.512,-0.80) {Instruction\\ring\strut};\node[align=center,font=\scriptsize] at (7.087,-0.80) {Load/store\\queues\strut};\node[align=center,font=\scriptsize] at (8.662,-0.80) {Sleeping\\\strut};
\draw[black!50] (-2.82,-1.16) -- (10.947,-1.16);
\node[anchor=west] at (-2.87,-1.42) {\emph{Sweep of 12 configurations}};
\node[anchor=west] at (-2.87,-1.80) {Speedup of the step};\node at (2.362,-1.80) {\footnotesize $\times$\nStepASweep};\node at (3.937,-1.80) {\footnotesize $\times$\nStepBSweep};\node at (5.512,-1.80) {\footnotesize $\times$\nStepCSweep};\node at (7.087,-1.80) {\footnotesize $\times$\nStepDSweep};\node at (8.662,-1.80) {\footnotesize $\times$\nStepESweep};\node at (10.159,-1.80) {\footnotesize $\times$\nTotalSweep};
\node[anchor=west] at (-2.87,-2.16) {\quad 95\% interval};\node at (2.362,-2.16) {\scriptsize \ci{StepASweep}};\node at (3.937,-2.16) {\scriptsize \ci{StepBSweep}};\node at (5.512,-2.16) {\scriptsize \ci{StepCSweep}};\node at (7.087,-2.16) {\scriptsize \ci{StepDSweep}};\node at (8.662,-2.16) {\scriptsize \ci{StepESweep}};\node at (10.159,-2.16) {\scriptsize \ci{TotalSweep}};
\node[anchor=west] at (-2.87,-2.52) {\quad range over traces};\node at (2.362,-2.52) {\scriptsize \rng{StepASweep}};\node at (3.937,-2.52) {\scriptsize \rng{StepBSweep}};\node at (5.512,-2.52) {\scriptsize \rng{StepCSweep}};\node at (7.087,-2.52) {\scriptsize \rng{StepDSweep}};\node at (8.662,-2.52) {\scriptsize \rng{StepESweep}};\node at (10.159,-2.52) {\scriptsize \rng{TotalSweep}};
\node[anchor=west] at (-2.87,-2.88) {Share of the gain (log)};\node at (2.362,-2.88) {\footnotesize \nShareASweep\%};\node at (3.937,-2.88) {\footnotesize \nShareBSweep\%};\node at (5.512,-2.88) {\footnotesize \nShareCSweep\%};\node at (7.087,-2.88) {\footnotesize \nShareDSweep\%};\node at (8.662,-2.88) {\footnotesize \nShareESweep\%};\node at (10.159,-2.88) {\footnotesize 100\%};
\node[anchor=west] at (-2.87,-3.24) {Share of the saved time};\node at (2.362,-3.24) {\footnotesize \nTimeShareASweep\%};\node at (3.937,-3.24) {\footnotesize \nTimeShareBSweep\%};\node at (5.512,-3.24) {\footnotesize \nTimeShareCSweep\%};\node at (7.087,-3.24) {\footnotesize \nTimeShareDSweep\%};\node at (8.662,-3.24) {\footnotesize \nTimeShareESweep\%};\node at (10.159,-3.24) {\footnotesize 100\%};
\draw[black!50] (-2.82,-3.49) -- (10.947,-3.49);
\node[anchor=west] at (-2.87,-3.75) {\emph{Base configuration}};
\node[anchor=west] at (-2.87,-4.13) {Speedup of the step};\node at (2.362,-4.13) {\footnotesize $\times$\nStepAOne};\node at (3.937,-4.13) {\footnotesize $\times$\nStepBOne};\node at (5.512,-4.13) {\footnotesize $\times$\nStepCOne};\node at (7.087,-4.13) {\footnotesize $\times$\nStepDOne};\node at (8.662,-4.13) {\footnotesize $\times$\nStepEOne};\node at (10.159,-4.13) {\footnotesize $\times$\nTotalOne};
\node[anchor=west] at (-2.87,-4.49) {\quad 95\% interval};\node at (2.362,-4.49) {\scriptsize \ci{StepAOne}};\node at (3.937,-4.49) {\scriptsize \ci{StepBOne}};\node at (5.512,-4.49) {\scriptsize \ci{StepCOne}};\node at (7.087,-4.49) {\scriptsize \ci{StepDOne}};\node at (8.662,-4.49) {\scriptsize \ci{StepEOne}};\node at (10.159,-4.49) {\scriptsize \ci{TotalOne}};
\node[anchor=west] at (-2.87,-4.85) {Share of the saved time};\node at (2.362,-4.85) {\footnotesize \nTimeShareAOne\%};\node at (3.937,-4.85) {\footnotesize \nTimeShareBOne\%};\node at (5.512,-4.85) {\footnotesize \nTimeShareCOne\%};\node at (7.087,-4.85) {\footnotesize \nTimeShareDOne\%};\node at (8.662,-4.85) {\footnotesize \nTimeShareEOne\%};\node at (10.159,-4.85) {\footnotesize 100\%};
\node[anchor=west] at (-2.87,-5.21) {Speedup so far};\node at (0.787,-5.21) {\footnotesize 1.00};\node at (2.362,-5.21) {\footnotesize \nCumAOne};\node at (3.937,-5.21) {\footnotesize \nCumBOne};\node at (5.512,-5.21) {\footnotesize \nCumCOne};\node at (7.087,-5.21) {\footnotesize \nCumDOne};\node at (8.662,-5.21) {\footnotesize \nCumEOne};
\draw[black!50] (-2.82,-5.46) -- (10.947,-5.46);
\end{tikzpicture}
\caption{The steps build on each other. The bars show the sweep. Each bar starts from the speed that the steps to its left have reached (light gray) and adds the gain of one step (color). The axis is logarithmic, so equal factors have equal heights. The speed after a step is the speed before it multiplied by the speedup of the step, which is given below the bar. The last column gives the product of the five factors. The shares divide the total gain, on a logarithmic scale (log) and in saved run time. All values are averages over nine traces.}
\label{fig:steps}
\Description{Bar chart of the speed after each step in the sweep, rising from 1.00 for the tuned baseline to \nTotalSweep{} for the complete version, with the largest increases at steps C, D and E. A table aligned below the bars gives the speedup of each step, its confidence interval, its range over the traces and its shares of the gain, and the values for the base configuration.}
\end{figure}

\textbf{Three steps give most of the gain.} The instruction ring, the load and store queues, and sleeping each make the simulator about 1.3 times as fast. Together they give \nShareThreeSweep\% of the gain on the logarithmic scale. In the base configuration, sleeping has the largest factor with \nStepEOne{}, against \nStepCOne{} and \nStepDOne{} for the ring and the queues.

\textbf{The core matters most.} Steps C and D rebuild the core and give \nShareCoreSweep\% of the gain together, and \nTimeShareCoreSweep\% of the saved run time. The core is only one of the units, but every instruction passes through all of its stages. The main idea of step C is to remove the copies between the stages, and that of step D is to remove the walks over a load queue of 128 entries.

\textbf{Sleeping saves less time than its factor suggests.} Step E gives \nShareESweep\% of the gain on the logarithmic scale, but only \nTimeShareESweep\% of the saved run time. It comes last, when the other costs are already small. We repeat the measurement of Section~\ref{sec:motivation} for each version. Idle updates take \nIdleTuned\% of the time in the tuned baseline and \nIdleD\% after step D, because the updates with work shrink much more. The estimated bound for skipping idle work grows from \nIdleBoundOfTuned{} to \nIdleBoundOfD. Step E reaches \nStepEOne{} in the same configuration. It does not reach the bound. One reason is that a unit makes at least one idle update before it goes to sleep, and a unit that is woken does not always find work. After step E, idle updates take \nIdleE\% of the time, and \nIdleCountE\% of the updates that are still carried out are idle. Even at the bound, sleeping would provide \nTimeShareEBound\% of the saved time in this configuration, and steps C and D together \nTimeShareCoreBound\%. The effect of sleeping depends on the program. Over the traces of the sweep, it ranges from a factor of \nStepESweepLo{} to \nStepESweepHi, and from \nTimeShareELo\% to \nTimeShareEHi\% of the saved time.

\textbf{The early returns.} Steps A and B drop the check that lets a unit with empty queues return at once, because sleeping replaces it. Without the check, a single idle update is \nIdleDearerB\% more expensive after step B than in the tuned baseline. This choice favors step E, so we also build versions that keep the check. After step B, the check makes the simulator \nRetB{} times as fast \ci{RetB} in the base configuration. After step D, it gives a factor of \nRetDSweep{} \ci{RetDSweep} in the sweep. Compared with this last version, sleeping gives a factor of \nERetSweep{} \ci{ERetSweep} instead of \nStepESweep, and \nTimeShareERetSweep\% of the saved time instead of \nTimeShareESweep\%. Section~\ref{sec:order} makes this comparison for every order.

\textbf{The steps outside the core give little.} Steps A and B give factors of \nStepASweep{} and \nStepBSweep. Changes of this size can also come from a different code layout, that is, from the addresses at which the linker places the functions~\cite{mytkowicz2009wrong}. We therefore link each version four more times with a different order of the object files and different padding, and measure all five layouts in the base configuration. The layout changes the average speed of a version by at most \nLaySpread\%. Over the 25 pairs of layouts, step A gives a factor between \nLayALo{} and \nLayAHi, with an average of \nLayA, and step B between \nLayBLo{} and \nLayBHi. Step A alone thus gives no gain that we can separate from the effect of the layout, while the small gain of step B appears in every pair. Step A is still necessary, because its channels wake the units in step E. Together, the two steps would look better if they kept the early returns. The layout matters little for the other steps: step C gives between \nLayCLo{} and \nLayCHi, step D between \nLayDLo{} and \nLayDHi, and step E between \nLayELo{} and \nLayEHi.

Two additional measurements in the base configuration look at single data structures. We take the final version and undo one of them. If the tags are read from the block records instead of the contiguous array, the speed of \sys{} does not change measurably (a factor of \nUndoTag{} \ci{UndoTag}). The array of tags thus contributes nothing measurable in the final version, so the gain of step B probably comes from its other changes. If the core finds ready and finished instructions, and ready and waiting loads, through sorted lists instead of bitmaps, it becomes slower by a factor of \nUndoBit{} \ci{UndoBit}. The variant still updates the bitmaps, so the factor slightly overstates their benefit. The bitmaps thus explain only a small part of steps C and D. We did not measure the other changes of these steps separately, such as records that stay in place and links that rely on their fixed positions.

\subsection{Order of the Steps}
\label{sec:order}
The contribution of a step depends on when it is applied, because the earlier steps change how much time is left for it. We therefore build four more versions. Three of them contain steps D, E, or both without step C, and the fourth contains steps C and E without step D. Without step C, the core moves its instructions through separate queues. Without step D, it walks over its old load queue. Together with the versions of Figure~\ref{fig:steps}, they give all six orders of the last three steps. Steps A and B come first in all orders, because our code for the other steps builds on them.

\begin{table}[t]
\caption{Speedup of steps C, D and E in all six orders, in the sweep. Steps A and B come first in all orders. The last column compares step E with a version without it that keeps the early returns of the baseline. The brackets give the 95\% confidence interval.}
\label{tab:order}
\small
\begin{tabular}{@{}lr@{ }lr@{ }lr@{ }lr@{ }l@{}}
\toprule
Order & \multicolumn{2}{l}{C: Instruction ring} & \multicolumn{2}{l}{D: Load/store queues} & \multicolumn{2}{l}{E: Sleeping} & \multicolumn{2}{l}{E, early returns kept}\\
\midrule
C, D, E & \nSiraCISweep & \ci{SiraCISweep} & \nSiraDISweep & \ci{SiraDISweep} & \nSiraEISweep & \ci{SiraEISweep} & \nERetPosISweep & \ci{ERetPosISweep}\\
D, C, E & \nSiraCIISweep & \ci{SiraCIISweep} & \nSiraDIISweep & \ci{SiraDIISweep} & \nSiraEISweep & \ci{SiraEISweep} & \nERetPosISweep & \ci{ERetPosISweep}\\
C, E, D & \nSiraCISweep & \ci{SiraCISweep} & \nSiraDIIISweep & \ci{SiraDIIISweep} & \nSiraEIISweep & \ci{SiraEIISweep} & \nERetPosIISweep & \ci{ERetPosIISweep}\\
D, E, C & \nSiraCIVSweep & \ci{SiraCIVSweep} & \nSiraDIISweep & \ci{SiraDIISweep} & \nSiraEIVSweep & \ci{SiraEIVSweep} & \nERetPosIVSweep & \ci{ERetPosIVSweep}\\
E, C, D & \nSiraCIIISweep & \ci{SiraCIIISweep} & \nSiraDIIISweep & \ci{SiraDIIISweep} & \nSiraEIIISweep & \ci{SiraEIIISweep} & \nERetPosIIISweep & \ci{ERetPosIIISweep}\\
E, D, C & \nSiraCIVSweep & \ci{SiraCIVSweep} & \nSiraDIVSweep & \ci{SiraDIVSweep} & \nSiraEIIISweep & \ci{SiraEIIISweep} & \nERetPosIIISweep & \ci{ERetPosIIISweep}\\
\bottomrule
\end{tabular}
\end{table}

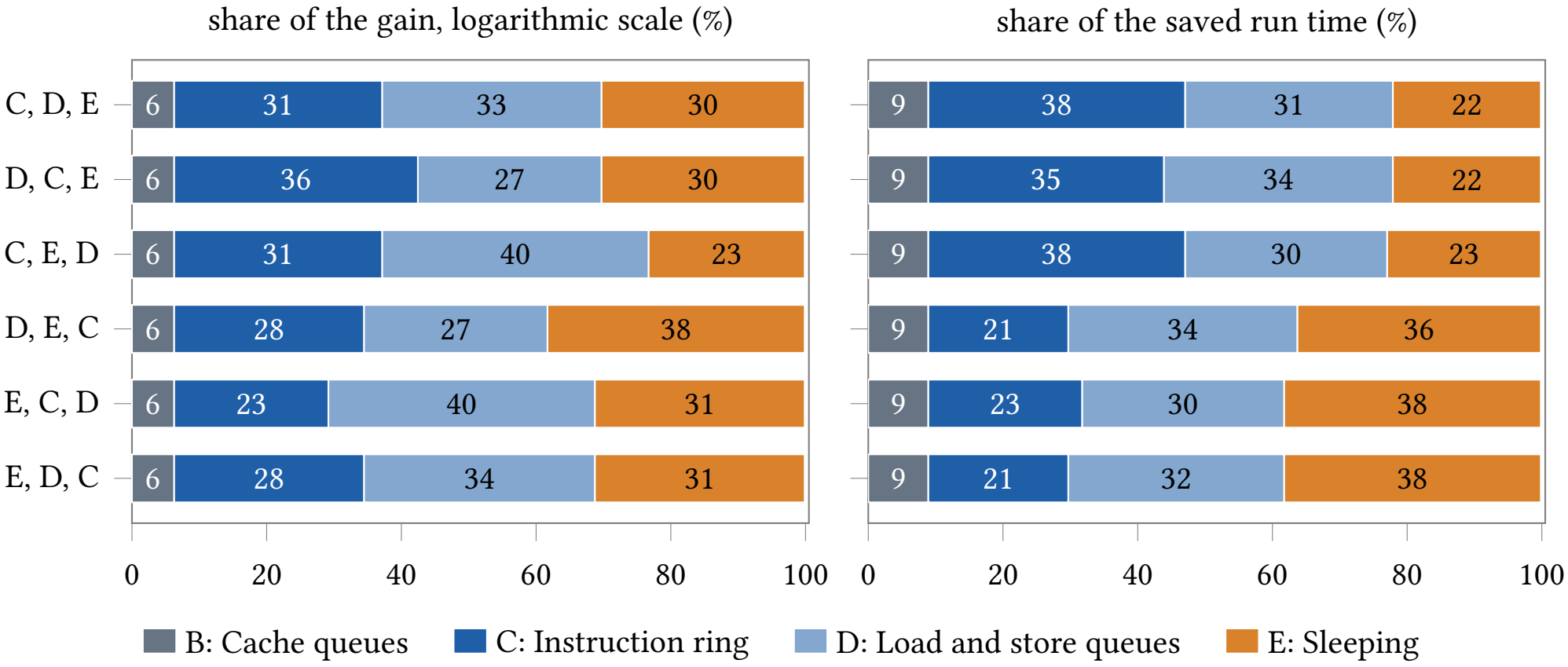
\begin{figure}[t]
\centering
\begin{tikzpicture}
\begin{groupplot}[group style={group size=2 by 1,horizontal sep=5mm,yticklabels at=edge left},scale only axis,width=57mm,height=39mm,xbar stacked,/pgf/bar width=11.5pt,xmin=0,xmax=100.5,ymin=0.4,ymax=6.6,ytick={1,...,6},yticklabels={{E, D, C},{E, C, D},{D, E, C},{C, E, D},{D, C, E},{C, D, E}},xtick={0,20,40,60,80,100},x tick label style={font=\footnotesize},title style={font=\footnotesize,yshift=-1.5mm},y tick label style={font=\footnotesize},axis line style={black!50},tick style={black!50},tick align=outside,tick pos=left,every node near coord/.append style={font=\footnotesize,/pgf/number format/precision=0,/pgf/number format/fixed}]
\nextgroupplot[title={share of the gain, logarithmic scale (\%)},legend to name=legorder,legend style={draw=none,font=\footnotesize,legend columns=-1,/tikz/every even column/.append style={column sep=3mm}}]
\addplot[fill=sB,draw=white,nodes near coords,nodes near coords style={white}] table[x=lB,y=y] {uretilen/sira.dat};
\addplot[fill=sC,draw=white,nodes near coords,nodes near coords style={white}] table[x=lC,y=y] {uretilen/sira.dat};
\addplot[fill=sD,draw=white,nodes near coords,nodes near coords style={black}] table[x=lD,y=y] {uretilen/sira.dat};
\addplot[fill=sE,draw=white,nodes near coords,nodes near coords style={black}] table[x=lE,y=y] {uretilen/sira.dat};
\legend{B: Cache queues,C: Instruction ring,D: Load and store queues,E: Sleeping}
\nextgroupplot[title={share of the saved run time (\%)}]
\addplot[fill=sB,draw=white,nodes near coords,nodes near coords style={white}] table[x=sB,y=y] {uretilen/sira.dat};
\addplot[fill=sC,draw=white,nodes near coords,nodes near coords style={white}] table[x=sC,y=y] {uretilen/sira.dat};
\addplot[fill=sD,draw=white,nodes near coords,nodes near coords style={black}] table[x=sD,y=y] {uretilen/sira.dat};
\addplot[fill=sE,draw=white,nodes near coords,nodes near coords style={black}] table[x=sE,y=y] {uretilen/sira.dat};
\end{groupplot}
\end{tikzpicture}

\pgfplotslegendfromname{legorder}
\caption{The shares of the steps in the total gain of the sweep, for all six orders of steps C, D and E. The label on the left gives the order in which the steps are applied. For comparison, all bars show the steps from B to E. Step A has a share of about zero and is left out. On both scales, the shares change with the order. In saved run time (right), the ring and sleeping exchange their shares when they exchange their places (compare the orders C, E, D and E, C, D).}
\label{fig:order}
\Description{Two groups of six stacked bars, one bar for each order. On the left, the share of step D is between \nOrdShareDSweepLo{} and \nOrdShareDSweepHi{} percent and that of step E between \nOrdShareESweepLo{} and \nOrdShareESweepHi{} percent. On the right, step C has between \nOrdTimeCSweepLo{} and \nOrdTimeCSweepHi{} percent, step D between \nOrdTimeDSweepLo{} and \nOrdTimeDSweepHi{} percent and step E between \nOrdTimeESweepLo{} and \nOrdTimeESweepHi{} percent.}
\end{figure}

Table~\ref{tab:order} shows the result. Each of the two steps inside the core reaches a larger factor when the other one is already there. If sleeping comes last, the ring gives \nSiraCISweep{} before the new load and store queues and \nSiraCIISweep{} after them, and the queues give \nSiraDIISweep{} before the ring and \nSiraDISweep{} after it. If sleeping comes first, the factors rise from \nSiraCIIISweep{} to \nSiraCIVSweep{} and from \nSiraDIVSweep{} to \nSiraDIIISweep. The saved time does not grow in the same way. The ring saves \nSiraTimeCISweep\% of the total saving before the queues and \nSiraTimeCIISweep\% after them, and the queues save \nSiraTimeDIISweep\% before the ring and \nSiraTimeDISweep\% after it. A step that comes late works on a program whose other costs are already smaller, so a similar saving is a larger part of the run time.

The ring and sleeping overlap. Without the new load and store queues, the ring gives \nSiraCISweep{} before sleeping and only \nSiraCIIISweep{} after it, and sleeping gives \nSiraEIIISweep{} before the ring and only \nSiraEIISweep{} after it. With these queues, the factors fall from \nSiraCIISweep{} to \nSiraCIVSweep{} and from \nSiraEIVSweep{} to \nSiraEISweep. Both remove a part of the same cost: an idle update takes \nIdleRing\% less time after the ring than before it. Sleeping reaches its largest factor, \nSiraEIVSweep, after the new load and store queues but before the ring, when the other costs are smaller and an idle update is still expensive.

Sleeping also profits from the missing early returns. Compared with versions that keep them, it gives a factor between \nOrdERetSweepLo{} and \nOrdERetSweepHi{} instead of \nOrdESweepLo{} to \nOrdESweepHi{} (last column of Table~\ref{tab:order}), and \nOrdTimeERetSweepLo\% to \nOrdTimeERetSweepHi\% of the saved time instead of \nOrdTimeESweepLo\% to \nOrdTimeESweepHi\%. The missing check is also a part of the reason why sleeping directly after step B gives \nSiraEIIIOne{} in the base configuration, more than the bound of \nIdleBoundOfTuned{} for the tuned baseline. With the check it gives \nERetPosIIIOne. The version after step B has a higher bound, \nIdleBoundOfB. On \nBoundOverB{} traces the measured factor exceeds even this bound, by up to \nBoundOverBMax\%, because the bound is only an estimate.

Figure~\ref{fig:order} divides the total gain. Of the ring and sleeping, the step that comes first saves the larger part: \nSiraTimeCISweep\% against \nSiraTimeEIISweep\% in the order C, E, D, and \nSiraTimeCIIISweep\% against \nSiraTimeEIIISweep\% in the order E, C, D. The load and store queues save between \nOrdTimeDSweepLo\% and \nOrdTimeDSweepHi\% in all orders, although their share on the logarithmic scale ranges from \nOrdShareDSweepLo\% to \nOrdShareDSweepHi\%.

A share is thus not a property of a step alone, on either scale. One result holds in all six orders and on both scales: on average over the traces, the two steps inside the core give more than half of the gain of the sweep, and more than sleeping. They provide \nOrdShareCoreSweepLo\% to \nOrdShareCoreSweepHi\% on the logarithmic scale and \nOrdTimeCoreSweepLo\% to \nOrdTimeCoreSweepHi\% of the saved time. Sleeping provides \nOrdShareESweepLo\% to \nOrdShareESweepHi\% and \nOrdTimeESweepLo\% to \nOrdTimeESweepHi\%. In the base configuration, the core provides \nOrdTimeCoreOneLo\% to \nOrdTimeCoreOneHi\% of the saved time, about half when sleeping comes first, and sleeping \nOrdTimeEOneLo\% to \nOrdTimeEOneHi\%. Single traces differ. When sleeping comes first, the core provides less than half of the saved time on \nCoreBelowSweep{} of the nine traces, and \nCoreMinTraceSweep\% on mcf.

\subsection{Several Cores}
\label{sec:multi}
Simulations of multicore processors take longest, so their speed matters most. We simulate 1, 2, 4 and 8 cores. For each number of cores, we draw six different workloads from the nine traces at random. The last-level cache grows with the number of cores, with 2\,MB per core, and the number of DRAM channels is 1, 1, 2 and 4. We use two configurations: one without prefetching, and one with a stride prefetcher in L1D, a next-line prefetcher in L2 and the SRRIP replacement policy in the last-level cache.

\begin{figure}[t]
\centering
\begin{tikzpicture}
\begin{groupplot}[group style={group size=2 by 1,horizontal sep=6mm,ylabels at=edge left,yticklabels at=edge left},width=0.53\linewidth,height=50mm,ybar,/pgf/bar width=24pt,/pgf/bar shift=0pt,xmin=0.45,xmax=4.55,ymin=0,ymax=3.9,ylabel={speedup over tuned},xlabel={simulated cores},xtick={1,2,3,4},xticklabels={1,2,4,8},title style={font=\footnotesize,yshift=-1.5mm},x tick label style={font=\footnotesize},y tick label style={font=\footnotesize},label style={font=\footnotesize},ymajorgrids,grid style={black!12},axis line style={black!50},tick style={black!50},every node near coord/.append style={font=\scriptsize,/pgf/number format/precision=2,/pgf/number format/fixed,/pgf/number format/fixed zerofill}]
\nextgroupplot[title={no prefetching},legend to name=legmulti,legend style={draw=none,font=\footnotesize,legend columns=-1,/tikz/every even column/.append style={column sep=4mm}}]
\addplot[fill=cB,draw=none,forget plot] table[x=x,y=m] {uretilen/cokn.dat};
\addplot[fill=cA,draw=none,nodes near coords,nodes near coords style={anchor=north,white}] table[x=x,y=mn] {uretilen/cokn.dat};
\addplot[draw=none,fill=none,forget plot,error bars/.cd,y dir=both,y explicit,error bar style={white,line width=2pt},error mark options={mark size=0pt}] table[x=x,y=m,y error plus=mh,y error minus=ml] {uretilen/cokn.dat};
\addplot[draw=none,fill=none,forget plot,error bars/.cd,y dir=both,y explicit,error bar style={black,line width=.6pt},error mark options={rotate=90,mark size=2.5pt,black}] table[x=x,y=m,y error plus=mh,y error minus=ml] {uretilen/cokn.dat};
\addplot[only marks,mark=none,forget plot,nodes near coords,point meta=explicit,nodes near coords style={anchor=south,yshift=1pt,black}] table[x=x,y expr=\thisrow{m}+\thisrow{mh},meta=m] {uretilen/cokn.dat};
\addlegendimage{fill=cB}
\legend{steps A to D,added by step E (sleeping)}
\nextgroupplot[title={with prefetching and SRRIP},]
\addplot[fill=cB,draw=none,forget plot] table[x=x,y=p] {uretilen/cokn.dat};
\addplot[fill=cA,draw=none,nodes near coords,nodes near coords style={anchor=north,white},forget plot] table[x=x,y=pn] {uretilen/cokn.dat};
\addplot[draw=none,fill=none,forget plot,error bars/.cd,y dir=both,y explicit,error bar style={white,line width=2pt},error mark options={mark size=0pt}] table[x=x,y=p,y error plus=ph,y error minus=pl] {uretilen/cokn.dat};
\addplot[draw=none,fill=none,forget plot,error bars/.cd,y dir=both,y explicit,error bar style={black,line width=.6pt},error mark options={rotate=90,mark size=2.5pt,black}] table[x=x,y=p,y error plus=ph,y error minus=pl] {uretilen/cokn.dat};
\addplot[only marks,mark=none,forget plot,nodes near coords,point meta=explicit,nodes near coords style={anchor=south,yshift=1pt,black}] table[x=x,y expr=\thisrow{p}+\thisrow{ph},meta=p] {uretilen/cokn.dat};
\end{groupplot}
\end{tikzpicture}

\pgfplotslegendfromname{legmulti}
\caption{Speedup over the tuned baseline for 1 to 8 simulated cores. A whole bar is the speedup of \sys{}, and its lower part is the speedup with steps A to D only. Bars show the geometric mean over six workloads, and lines show the smallest and the largest value of \sys{}. The workloads are drawn separately for each number of cores, so the bars also differ in their programs.}
\label{fig:multi}
\Description{Two bar charts of speedup for 1, 2, 4 and 8 simulated cores, one without and one with prefetching. The speedup falls from \nMCIm{} to \nMCVIIIm{} without prefetching and from \nMCIp{} to \nMCVIIIp{} with prefetching. Steps A to D give \nMCNoSleepVIIIm{} and \nMCNoSleepVIIIp{} with eight cores.}
\end{figure}
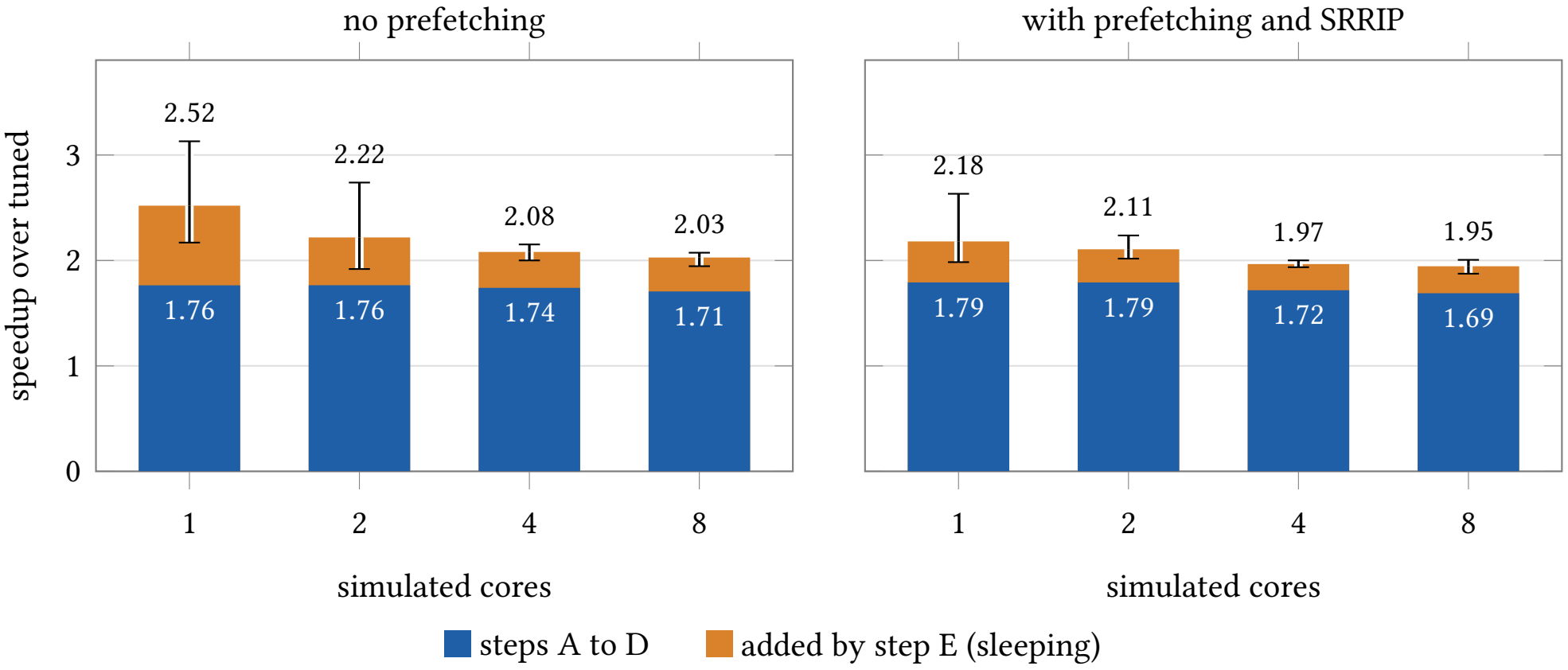

Figure~\ref{fig:multi} shows the result. With four cores, \sys{} is \nMCIVm{} times as fast as the tuned baseline without prefetching and \nMCIVp{} times with prefetching. With eight cores, the factors are \nMCVIIIm{} and \nMCVIIIp. The steps inside and around the units, A to D, give most of it: \nMCNoSleepVIIIm{} and \nMCNoSleepVIIIp{} for eight cores.

The factor for a single core is larger, \nMCIm{} and \nMCIp. A part of this difference comes from the workloads, because the six traces drawn for a single core do not include leela and xz, which gain least. Another part comes from the way ChampSim runs a workload. A core that has finished its instructions keeps running until all cores have finished, so every trace runs for the same number of cycles. A program with a high number of instructions per cycle therefore has a larger weight than in a single-core run, and these programs often gain less.

To see how much these two effects explain together, we compute from the single-core runs what we expect for eight cores without prefetching. For each trace we divide the run time by the number of simulated cycles, and we add up these values over the traces of a workload. This assumes that a trace takes the same time per cycle in a workload as alone. The expected factor is \nMCExpVIII, and we measure \nMCVIIIm. The workloads thus account for more than half of the decrease from one to eight cores. The rest appears in both parts of the design. For steps A to D, we expect \nMCExpNoSleepVIII{} and measure \nMCNoSleepVIIIm. For step E, we expect \nMCExpSleepVIII{} and measure \nMCSleepVIIIm. One possible cause is the main loop. With more than 16 units, and thus with two or more cores, it sorts the list of units in every cycle in all versions. We have not measured how much this contributes.

Sleeping still helps although the units of all eight cores are almost never idle at the same time. In the tuned baseline, the main loop spends at most \nIdleEight\% of the run time outside the updates in cycles without any progress. The main loop can rarely skip a cycle, but each unit sleeps on its own.

\subsection{Sensitivity}
\label{sec:sens}
\textbf{Complex prefetchers.} A module does the same work in all versions, so an expensive module lowers the speedup. We measure two complex prefetchers that come with ChampSim, both at the second-level cache. With the signature path prefetcher (SPP)~\cite{kim2016spp}, \sys{} is \nHeavySpp{} times as fast as the tuned baseline \rng{HeavySpp}. With an access map prefetcher~\cite{ishii2009ampm}, which searches large tables at each access, the factor is \nHeavyAmpm{} \rng{HeavyAmpm}. A user with an expensive module gains more from making the module itself faster.

\textbf{Modules without promises.} The modules that come with ChampSim make the promises of Section~\ref{sec:contract}. A module that its author wrote for the original simulator makes none. To measure what this costs, we copy three modules and remove their promises: a stride prefetcher in L2, the LRU replacement policy of all caches, and the branch predictor. Both simulators run the same copies, and the output is the same in all runs. With all promises, \sys{} is \nPromiseAll{} times as fast as the tuned baseline in this configuration \rng{PromiseAll}. If the prefetcher makes no promise, the factor is \nPromisePf{} \rng{PromisePf}. If none of the three modules makes a promise, it is \nPromiseNone{} \rng{PromiseNone}. In this last case, \sys{} is \nPromiseCostCevik{} times and the tuned baseline \nPromiseCostTuned{} times slower than with all promises. Both then call the branch predictor for every instruction. Unchanged modules of this kind thus keep most of the gain, and an author who adds one short function to each module gets the rest.

\textbf{Longer runs.} We simulate all nine traces with 20 million instructions of warm-up and 100 million instructions of measurement, 48 times our usual length, in the base configuration. \sys{} is \nTotalLong{} times as fast as the tuned baseline \rng{TotalLong}. The short runs give \nTotalOne. Single traces change more, and the largest change is that of fotonik3d, from \nLongFotoShort{} to \nLongFoto. The shares on the logarithmic scale are also similar: \nShareCoreLong\% (long) and \nShareCoreOne\% (short) for steps C and D, and \nShareELong\% and \nShareEOne\% for step E.

\section{Discussion}
\label{sec:discussion}
\textbf{What transfers to other simulators.} The factors in this paper belong to ChampSim. We expect the order of the questions to be useful elsewhere. A developer should first apply the simple corrections, since they are cheap and can outweigh everything else. The next question is how much time the idle updates take, not how many there are. A counter in the main loop answers it (Figure~\ref{fig:idle}). If idle time is a small part, the developer should first look for records that move and for queues that are searched, and then measure the idle time again. In our case, its share grows from \nIdleTuned\% to \nIdleD\% on the way. The gain of a step depends on what a simulator already does. For example, gem5 passes instructions between stages by pointer, so we expect it to gain less from step C.

\textbf{Identical output as a development tool.} The requirement of identical output also helped the development. It turned every change into a question with a yes-or-no answer. A rule that wakes a unit one cycle late delays a request, and the delay appears in the counters. We could therefore rewrite almost every data structure of the simulator without examining the plausibility of the results. An approximate simulator does not offer this check, because each change moves its results a little.

\textbf{Combination with other methods.} \sys{} runs the same model as ChampSim, so it can be combined with sampling and with running several configurations in parallel on different host cores. Sampling reduces the number of simulated instructions, and \sys{} the time for each of them.

\section{Related Work}
\label{sec:related}
\textbf{Faster simulation with unchanged results.} The closest work in spirit comes from network simulation. Walsh and Sirer~\cite{walsh2004staged} define when two discrete-event simulators are equivalent, and accept only optimizations that satisfy the definition. Their \emph{staged simulation} avoids repeated computation by caching results, and makes ns2 more than 30 times as fast as a tuned version of it. They also measure how the speed grows when they add one level of caching after the other. Like them, we compare with a tuned baseline and do not accept a change in the results. The source of the gain is different. A processor simulator rarely repeats a large computation. It performs many small updates, and the question is how much state each of them touches. For processors, FastSim~\cite{schnarr1998fastsim} remembers the effects of previous simulation steps and replays them when the same state occurs again, which gives a factor of 5 to 12 over the same simulator without this technique and exactly the same cycle counts~\cite{schnarr2001facile}. The stored state is a chosen part of the pipeline. Caches and branch predictors stay outside it and are simulated each time, so the method works best when the state inside the pipeline repeats often. The programmer has to divide the simulator into the two parts, which FastSim does by hand and the Facile compiler does for simulators written in its own language. \sys{} keeps the code in C++ and needs no such division. Trace reduction can also be exact. FastSlim~\cite{jin2001fastslim} removes references from a trace without changing the results that a simulator of an I/O cache needs. A cycle-level processor simulator needs every instruction, so we keep the complete trace.

\textbf{Skipping idle work.} Several simulators avoid updates that have no effect. In simulators of digital circuits, the question is old: most signals do not change in a cycle, but finding out which ones do can cost more than computing all of them. ESSENT~\cite{beamer2020essent} reduces this cost by tracking activity for groups of signals, and shows how the group size trades the cost of tracking against the work that is skipped. For systems of several processors, CATS~\cite{kim2007cats} skips the idle cycles of a processor whose operating system reports that it is idle, and remains cycle-accurate. The out-of-order model of gem5~\cite{binkert2011gem5} records the activity of its stages and stops its clock when there is none. Akita~\cite{akita2026} provides a similar mechanism in a general simulation engine, ACALSim~\cite{acalsim2026} advances the clock over idle cycles, and DRAM simulators jump to the next cycle in which a command can be issued~\cite{steiner2022dramsys,hansson2014dram}. The developers of the Vortex GPU simulator~\cite{tine2021vortex} recently rebuilt its kernel so that a unit runs only when it has work, and report that the simulated cycles stay the same~\cite{vortexpr}. Our step E uses the same idea, and Section~\ref{sec:motivation} asks the question of ESSENT for a processor simulator, in which an idle update costs little. We add the measurement of its share in the total gain, the bound that explains this share, the contract with user-written modules, and a mode that checks each sleep decision.

\textbf{Data structures of processor simulators.} The structures in steps B to D also have predecessors. SimpleScalar~\cite{austin2002simplescalar} links an instruction to those that depend on it and keeps a queue of ready instructions. PTLsim~\cite{yourst2007ptlsim} and MARSS~\cite{patel2011marss} keep instructions in a ring buffer, and PTLsim uses vector instructions and bitmaps to wake them. ZSim~\cite{sanchez2013zsim} stores cache tags contiguously. Each of these simulators has its own processor model, so the effect of a structure on speed cannot be separated from the effect of the model. Outside simulation, storing the parts of a record that are read often apart from the rest is known as structure splitting~\cite{chilimbi1999splitting}, and step B applies it to the records of a cache. We bring the structures into one existing model, keep its output fixed, and measure them one after the other.

\textbf{Measuring performance.} Umeike et al.~\cite{umeike2023profiling} study how gem5 uses the host processor and how its speed depends on it. Park et al.~\cite{park2026gem5} tune the compiler and the system for gem5. We apply compiler optimizations to all versions, including the baseline, and study what remains. Georges et al.~\cite{georges2007rigorous} show that comparisons of run times can mislead without repeated runs and confidence intervals, and we report both. The contributions of several changes to one program are not independent. Fields et al.~\cite{fields2003icost} define the \emph{interaction cost} of two bottlenecks in a processor for this reason, and we measure several orders of the steps. The position of code and data in memory also changes the speed~\cite{mytkowicz2009wrong}, and STABILIZER~\cite{curtsinger2013stabilizer} randomizes it during the run to make comparisons sound.

\textbf{Approximate and parallel simulation.} Parallel simulation can keep the results. HORNET~\cite{ren2012hornet} simulates a multicore processor on several host cores and stays cycle-accurate if the threads synchronize in every cycle. Huerta and Gonz\'alez~\cite{huerta2024parallel} parallelize a GPU simulator so that it gives the same results with any number of threads. We make the sequential program faster, which leaves the other host cores free for more simulations. Other methods accept a difference. Sampling simulates a small part of a program in detail and estimates the rest~\cite{sherwood2002simpoint,wunderlich2003smarts,wunderlich2006tomacs}. Sniper~\cite{carlson2014sniper} replaces the detailed core with an analytical model. ZSim~\cite{sanchez2013zsim} and ParTejas~\cite{malhotra2017partejas}, the parallel version of the trace-driven simulator Tejas~\cite{sarangi2015tejas}, simulate the cores of a multicore processor in parallel and relax their synchronization. ChunkedTejas~\cite{kalayappan2020chunked} divides a trace into chunks and simulates them in parallel, with an average error of 0.2\% in instructions per cycle in its best configuration. These methods reach higher speeds than ours. They change the results by an amount that has to be estimated, and most of them contain a detailed simulator that would benefit from being faster. FPGA platforms replace the software simulator by hardware. PiDRAM~\cite{olgun2023pidram} connects a RISC-V system on an FPGA to real DRAM chips, and evaluates operations that the DRAM chips perform themselves. EasyDRAM~\cite{canpolat2025easydram} scales the time so that a slow processor on the FPGA behaves like a faster one. Both serve studies of DRAM. ChampSim serves studies that change the caches, the prefetchers and the branch predictors themselves, which is easier in software.

\section{Conclusion}
A cycle-level simulator can become much faster without changing a single byte of its output. Starting from a version of ChampSim that already contains the simple improvements we found, five steps make the simulator \nTotalSweep{} times as fast in a sweep of configurations. The factor is about two with eight simulated cores, and it is lower when a user module dominates the run time. The measurement after each step shows that the gain has several sources. Skipping idle work saves \nOrdTimeESweepLo\% to \nOrdTimeESweepHi\% of the time that all steps save together, depending on the order, and \nOrdTimeERetSweepLo\% to \nOrdTimeERetSweepHi\% if the versions without sleeping keep a simple check for empty queues. Idle updates are nevertheless the large majority. In every order, more than half of the average saving in the sweep comes from two changes inside the core that let an update touch only what it changes: instructions stay in place, and searches visit only the entries concerned. User-written modules that use the documented interfaces keep working because the simulator does not rely on properties they have not promised, and a shadow mode checks the sleep decisions of a run. We hope that the measured steps help developers of other simulators to decide where to begin.

\textbf{Code and data availability.} The code of \sys{}, the tuned baseline and every measured step is available at \url{https://github.com/prof-oguzergin/cevik} under the Apache~2.0 license, together with the test modules, the raw measurements, and scripts that repeat the measurements and compute the results.

\begin{acks}
The author used Claude (Anthropic) to draft and revise the text, to write the changes to the simulator, the tests and the scripts, and to run the simulations. The author is responsible for the content.
\end{acks}

\bibliographystyle{ACM-Reference-Format}
\bibliography{kaynak}


\begin{thebibliography}{42}


\ifx \showCODEN    \undefined \def \showCODEN     #1{\unskip}     \fi
\ifx \showISBNx    \undefined \def \showISBNx     #1{\unskip}     \fi
\ifx \showISBNxiii \undefined \def \showISBNxiii  #1{\unskip}     \fi
\ifx \showISSN     \undefined \def \showISSN      #1{\unskip}     \fi
\ifx \showLCCN     \undefined \def \showLCCN      #1{\unskip}     \fi
\ifx \shownote     \undefined \def \shownote      #1{#1}          \fi
\ifx \showarticletitle \undefined \def \showarticletitle #1{#1}   \fi
\ifx \showURL      \undefined \def \showURL       {\relax}        \fi
\providecommand\bibfield[2]{#2}
\providecommand\bibinfo[2]{#2}
\providecommand\natexlab[1]{#1}
\providecommand\showeprint[2][]{arXiv:#2}

\bibitem[Austin et~al\mbox{.}(2002)]%
        {austin2002simplescalar}
\bibfield{author}{\bibinfo{person}{Todd Austin}, \bibinfo{person}{Eric Larson},
  {and} \bibinfo{person}{Dan Ernst}.} \bibinfo{year}{2002}\natexlab{}.
\newblock \showarticletitle{{SimpleScalar}: An Infrastructure for Computer
  System Modeling}.
\newblock \bibinfo{journal}{\emph{Computer}} \bibinfo{volume}{35},
  \bibinfo{number}{2} (\bibinfo{year}{2002}), \bibinfo{pages}{59--67}.
\newblock
\href{https://doi.org/10.1109/2.982917}{doi:\nolinkurl{10.1109/2.982917}}


\bibitem[Beamer and Donofrio(2020)]%
        {beamer2020essent}
\bibfield{author}{\bibinfo{person}{Scott Beamer} {and} \bibinfo{person}{David
  Donofrio}.} \bibinfo{year}{2020}\natexlab{}.
\newblock \showarticletitle{Efficiently Exploiting Low Activity Factors to
  Accelerate {RTL} Simulation}. In \bibinfo{booktitle}{\emph{Proceedings of the
  57th ACM/IEEE Design Automation Conference (DAC)}}. \bibinfo{pages}{1--6}.
\newblock
\href{https://doi.org/10.1109/DAC18072.2020.9218632}{doi:\nolinkurl{10.1109/DAC18072.2020.9218632}}


\bibitem[Binkert et~al\mbox{.}(2011)]%
        {binkert2011gem5}
\bibfield{author}{\bibinfo{person}{Nathan Binkert}, \bibinfo{person}{Bradford
  Beckmann}, \bibinfo{person}{Gabriel Black}, \bibinfo{person}{Steven~K.
  Reinhardt}, \bibinfo{person}{Ali Saidi}, \bibinfo{person}{Arkaprava Basu},
  \bibinfo{person}{Joel Hestness}, \bibinfo{person}{Derek~R. Hower},
  \bibinfo{person}{Tushar Krishna}, \bibinfo{person}{Somayeh Sardashti},
  \bibinfo{person}{Rathijit Sen}, \bibinfo{person}{Korey Sewell},
  \bibinfo{person}{Muhammad Shoaib}, \bibinfo{person}{Nilay Vaish},
  \bibinfo{person}{Mark~D. Hill}, {and} \bibinfo{person}{David~A. Wood}.}
  \bibinfo{year}{2011}\natexlab{}.
\newblock \showarticletitle{The gem5 Simulator}.
\newblock \bibinfo{journal}{\emph{ACM SIGARCH Computer Architecture News}}
  \bibinfo{volume}{39}, \bibinfo{number}{2} (\bibinfo{year}{2011}),
  \bibinfo{pages}{1--7}.
\newblock
\href{https://doi.org/10.1145/2024716.2024718}{doi:\nolinkurl{10.1145/2024716.2024718}}


\bibitem[Canpolat et~al\mbox{.}(2025)]%
        {canpolat2025easydram}
\bibfield{author}{\bibinfo{person}{O{\u{g}}uzhan Canpolat},
  \bibinfo{person}{Ataberk Olgun}, \bibinfo{person}{David Novo},
  \bibinfo{person}{O{\u{g}}uz Ergin}, {and} \bibinfo{person}{Onur Mutlu}.}
  \bibinfo{year}{2025}\natexlab{}.
\newblock \showarticletitle{{EasyDRAM}: An {FPGA}-based Infrastructure for Fast
  and Accurate End-to-End Evaluation of Emerging {DRAM} Techniques}. In
  \bibinfo{booktitle}{\emph{Proceedings of the 55th Annual IEEE/IFIP
  International Conference on Dependable Systems and Networks (DSN)}}.
  \bibinfo{pages}{331--344}.
\newblock
\href{https://doi.org/10.1109/DSN64029.2025.00042}{doi:\nolinkurl{10.1109/DSN64029.2025.00042}}


\bibitem[Canpolat et~al\mbox{.}(2024)]%
        {canpolat2024breakhammer}
\bibfield{author}{\bibinfo{person}{O{\u{g}}uzhan Canpolat},
  \bibinfo{person}{A.~Giray Ya{\u{g}}l{\i}k{\c{c}}{\i}},
  \bibinfo{person}{Ataberk Olgun}, \bibinfo{person}{{\.I}smail~Emir
  Y{\"u}ksel}, \bibinfo{person}{Yahya~Can Tu{\u{g}}rul},
  \bibinfo{person}{Konstantinos Kanellopoulos}, \bibinfo{person}{O{\u{g}}uz
  Ergin}, {and} \bibinfo{person}{Onur Mutlu}.} \bibinfo{year}{2024}\natexlab{}.
\newblock \showarticletitle{{BreakHammer}: Enhancing {RowHammer} Mitigations by
  Carefully Throttling Suspect Threads}. In
  \bibinfo{booktitle}{\emph{Proceedings of the 57th IEEE/ACM International
  Symposium on Microarchitecture (MICRO)}}. \bibinfo{pages}{915--934}.
\newblock
\href{https://doi.org/10.1109/MICRO61859.2024.00072}{doi:\nolinkurl{10.1109/MICRO61859.2024.00072}}


\bibitem[Carlson et~al\mbox{.}(2014)]%
        {carlson2014sniper}
\bibfield{author}{\bibinfo{person}{Trevor~E. Carlson}, \bibinfo{person}{Wim
  Heirman}, \bibinfo{person}{Stijn Eyerman}, \bibinfo{person}{Ibrahim Hur},
  {and} \bibinfo{person}{Lieven Eeckhout}.} \bibinfo{year}{2014}\natexlab{}.
\newblock \showarticletitle{An Evaluation of High-Level Mechanistic Core
  Models}.
\newblock \bibinfo{journal}{\emph{ACM Transactions on Architecture and Code
  Optimization}} \bibinfo{volume}{11}, \bibinfo{number}{3}
  (\bibinfo{year}{2014}), \bibinfo{pages}{1--25}.
\newblock
\href{https://doi.org/10.1145/2629677}{doi:\nolinkurl{10.1145/2629677}}


\bibitem[Chilimbi et~al\mbox{.}(1999)]%
        {chilimbi1999splitting}
\bibfield{author}{\bibinfo{person}{Trishul~M. Chilimbi}, \bibinfo{person}{Bob
  Davidson}, {and} \bibinfo{person}{James~R. Larus}.}
  \bibinfo{year}{1999}\natexlab{}.
\newblock \showarticletitle{Cache-Conscious Structure Definition}. In
  \bibinfo{booktitle}{\emph{Proceedings of the ACM SIGPLAN 1999 Conference on
  Programming Language Design and Implementation (PLDI)}}.
  \bibinfo{pages}{13--24}.
\newblock
\href{https://doi.org/10.1145/301618.301635}{doi:\nolinkurl{10.1145/301618.301635}}


\bibitem[Curtsinger and Berger(2013)]%
        {curtsinger2013stabilizer}
\bibfield{author}{\bibinfo{person}{Charlie Curtsinger} {and}
  \bibinfo{person}{Emery~D. Berger}.} \bibinfo{year}{2013}\natexlab{}.
\newblock \showarticletitle{{STABILIZER}: Statistically Sound Performance
  Evaluation}. In \bibinfo{booktitle}{\emph{Proceedings of the 18th
  International Conference on Architectural Support for Programming Languages
  and Operating Systems (ASPLOS)}}. \bibinfo{pages}{219--228}.
\newblock
\href{https://doi.org/10.1145/2451116.2451141}{doi:\nolinkurl{10.1145/2451116.2451141}}


\bibitem[Fields et~al\mbox{.}(2003)]%
        {fields2003icost}
\bibfield{author}{\bibinfo{person}{Brian~A. Fields}, \bibinfo{person}{Rastislav
  Bod{\'i}k}, \bibinfo{person}{Mark~D. Hill}, {and} \bibinfo{person}{Chris~J.
  Newburn}.} \bibinfo{year}{2003}\natexlab{}.
\newblock \showarticletitle{Using Interaction Costs for Microarchitectural
  Bottleneck Analysis}. In \bibinfo{booktitle}{\emph{Proceedings of the 36th
  Annual IEEE/ACM International Symposium on Microarchitecture (MICRO)}}.
  \bibinfo{pages}{228--239}.
\newblock
\href{https://doi.org/10.1109/MICRO.2003.1253198}{doi:\nolinkurl{10.1109/MICRO.2003.1253198}}


\bibitem[Georges et~al\mbox{.}(2007)]%
        {georges2007rigorous}
\bibfield{author}{\bibinfo{person}{Andy Georges}, \bibinfo{person}{Dries
  Buytaert}, {and} \bibinfo{person}{Lieven Eeckhout}.}
  \bibinfo{year}{2007}\natexlab{}.
\newblock \showarticletitle{Statistically Rigorous {Java} Performance
  Evaluation}. In \bibinfo{booktitle}{\emph{Proceedings of the 22nd Annual ACM
  SIGPLAN Conference on Object-Oriented Programming Systems, Languages and
  Applications (OOPSLA)}}. \bibinfo{pages}{57--76}.
\newblock
\href{https://doi.org/10.1145/1297027.1297033}{doi:\nolinkurl{10.1145/1297027.1297033}}


\bibitem[Gober et~al\mbox{.}(2022)]%
        {gober2022champsim}
\bibfield{author}{\bibinfo{person}{Nathan Gober}, \bibinfo{person}{Gino
  Chacon}, \bibinfo{person}{Lei Wang}, \bibinfo{person}{Paul~V. Gratz},
  \bibinfo{person}{Daniel~A. Jim{\'e}nez}, \bibinfo{person}{Elvira Teran},
  \bibinfo{person}{Seth Pugsley}, {and} \bibinfo{person}{Jinchun Kim}.}
  \bibinfo{year}{2022}\natexlab{}.
\newblock \bibinfo{title}{The {Championship Simulator}: Architectural
  Simulation for Education and Competition}.
\newblock
\showeprint[arxiv]{2210.14324}~[cs.AR]


\bibitem[Hansson et~al\mbox{.}(2014)]%
        {hansson2014dram}
\bibfield{author}{\bibinfo{person}{Andreas Hansson}, \bibinfo{person}{Neha
  Agarwal}, \bibinfo{person}{Aasheesh Kolli}, \bibinfo{person}{Thomas Wenisch},
  {and} \bibinfo{person}{Aniruddha~N. Udipi}.} \bibinfo{year}{2014}\natexlab{}.
\newblock \showarticletitle{Simulating {DRAM} Controllers for Future System
  Architecture Exploration}. In \bibinfo{booktitle}{\emph{Proceedings of the
  IEEE International Symposium on Performance Analysis of Systems and Software
  (ISPASS)}}. \bibinfo{pages}{201--210}.
\newblock
\href{https://doi.org/10.1109/ISPASS.2014.6844484}{doi:\nolinkurl{10.1109/ISPASS.2014.6844484}}


\bibitem[Huerta and Gonz{\'a}lez(2025)]%
        {huerta2024parallel}
\bibfield{author}{\bibinfo{person}{Rodrigo Huerta} {and}
  \bibinfo{person}{Antonio Gonz{\'a}lez}.} \bibinfo{year}{2025}\natexlab{}.
\newblock \bibinfo{title}{Parallelizing a Modern {GPU} Simulator}.
\newblock
\showeprint[arxiv]{2502.14691}


\bibitem[Ishii et~al\mbox{.}(2009)]%
        {ishii2009ampm}
\bibfield{author}{\bibinfo{person}{Yasuo Ishii}, \bibinfo{person}{Mary Inaba},
  {and} \bibinfo{person}{Kei Hiraki}.} \bibinfo{year}{2009}\natexlab{}.
\newblock \showarticletitle{Access Map Pattern Matching for Data Cache
  Prefetch}. In \bibinfo{booktitle}{\emph{Proceedings of the 23rd International
  Conference on Supercomputing (ICS)}}. \bibinfo{pages}{499--500}.
\newblock
\href{https://doi.org/10.1145/1542275.1542349}{doi:\nolinkurl{10.1145/1542275.1542349}}


\bibitem[Jaleel et~al\mbox{.}(2010)]%
        {jaleel2010rrip}
\bibfield{author}{\bibinfo{person}{Aamer Jaleel}, \bibinfo{person}{Kevin~B.
  Theobald}, \bibinfo{person}{Simon~C. {Steely Jr.}}, {and}
  \bibinfo{person}{Joel Emer}.} \bibinfo{year}{2010}\natexlab{}.
\newblock \showarticletitle{High Performance Cache Replacement Using
  Re-Reference Interval Prediction ({RRIP})}. In
  \bibinfo{booktitle}{\emph{Proceedings of the 37th Annual International
  Symposium on Computer Architecture (ISCA)}}. \bibinfo{pages}{60--71}.
\newblock
\href{https://doi.org/10.1145/1815961.1815971}{doi:\nolinkurl{10.1145/1815961.1815971}}


\bibitem[Jannat et~al\mbox{.}(2026)]%
        {akita2026}
\bibfield{author}{\bibinfo{person}{Sabila~Al Jannat}, \bibinfo{person}{Ying
  Li}, \bibinfo{person}{Mengyang He}, \bibinfo{person}{Xuzhong Wang},
  \bibinfo{person}{Huizhi Zhao}, \bibinfo{person}{Jingxiang Sun},
  \bibinfo{person}{Daoxuan Xu}, \bibinfo{person}{Enze Xu}, {and}
  \bibinfo{person}{Yifan Sun}.} \bibinfo{year}{2026}\natexlab{}.
\newblock \bibinfo{title}{{Akita}: A High Usability Simulation Framework for
  Computer Architecture}.
\newblock
\showeprint[arxiv]{2604.28073}


\bibitem[Jin et~al\mbox{.}(2001)]%
        {jin2001fastslim}
\bibfield{author}{\bibinfo{person}{Wei Jin}, \bibinfo{person}{Xiaobai Sun},
  {and} \bibinfo{person}{Jeffrey~S. Chase}.} \bibinfo{year}{2001}\natexlab{}.
\newblock \showarticletitle{{FastSlim}: Prefetch-Safe Trace Reduction for {I/O}
  Cache Simulation}.
\newblock \bibinfo{journal}{\emph{ACM Transactions on Modeling and Computer
  Simulation}} \bibinfo{volume}{11}, \bibinfo{number}{2}
  (\bibinfo{year}{2001}), \bibinfo{pages}{125--160}.
\newblock
\href{https://doi.org/10.1145/384169.384170}{doi:\nolinkurl{10.1145/384169.384170}}


\bibitem[Kalayappan et~al\mbox{.}(2020)]%
        {kalayappan2020chunked}
\bibfield{author}{\bibinfo{person}{Rajshekar Kalayappan},
  \bibinfo{person}{Avantika Chhabra}, {and} \bibinfo{person}{Smruti~R.
  Sarangi}.} \bibinfo{year}{2020}\natexlab{}.
\newblock \showarticletitle{{ChunkedTejas}: A Chunking-Based Approach to
  Parallelizing a Trace-Driven Architectural Simulator}.
\newblock \bibinfo{journal}{\emph{ACM Transactions on Modeling and Computer
  Simulation}} \bibinfo{volume}{30}, \bibinfo{number}{3}
  (\bibinfo{year}{2020}), \bibinfo{pages}{1--21}.
\newblock
\href{https://doi.org/10.1145/3375397}{doi:\nolinkurl{10.1145/3375397}}


\bibitem[Kim et~al\mbox{.}(2007)]%
        {kim2007cats}
\bibfield{author}{\bibinfo{person}{Dohyung Kim}, \bibinfo{person}{Soonhoi Ha},
  {and} \bibinfo{person}{Rajesh Gupta}.} \bibinfo{year}{2007}\natexlab{}.
\newblock \showarticletitle{{CATS}: Cycle Accurate Transaction-driven
  Simulation with Multiple Processor Simulators}. In
  \bibinfo{booktitle}{\emph{Proceedings of the Design, Automation and Test in
  Europe Conference (DATE)}}. \bibinfo{pages}{1--6}.
\newblock
\href{https://doi.org/10.1109/DATE.2007.364685}{doi:\nolinkurl{10.1109/DATE.2007.364685}}


\bibitem[Kim et~al\mbox{.}(2016)]%
        {kim2016spp}
\bibfield{author}{\bibinfo{person}{Jinchun Kim}, \bibinfo{person}{Seth~H.
  Pugsley}, \bibinfo{person}{Paul~V. Gratz}, \bibinfo{person}{A.~L.~Narasimha
  Reddy}, \bibinfo{person}{Chris Wilkerson}, {and} \bibinfo{person}{Zeshan
  Chishti}.} \bibinfo{year}{2016}\natexlab{}.
\newblock \showarticletitle{Path Confidence Based Lookahead Prefetching}. In
  \bibinfo{booktitle}{\emph{Proceedings of the 49th Annual IEEE/ACM
  International Symposium on Microarchitecture (MICRO)}}.
  \bibinfo{pages}{1--12}.
\newblock
\href{https://doi.org/10.1109/MICRO.2016.7783763}{doi:\nolinkurl{10.1109/MICRO.2016.7783763}}


\bibitem[Lin et~al\mbox{.}(2026)]%
        {acalsim2026}
\bibfield{author}{\bibinfo{person}{Wei-Fen Lin}, \bibinfo{person}{Jen-Chien
  Chang}, \bibinfo{person}{Yen-Po Chen}, \bibinfo{person}{Zi-Yi Tai},
  \bibinfo{person}{Yu-Cheng Chang}, \bibinfo{person}{Chia-Pao Chiang},
  \bibinfo{person}{Yu-Yang Lee}, {and} \bibinfo{person}{Yu-Jie Wan}.}
  \bibinfo{year}{2026}\natexlab{}.
\newblock \bibinfo{title}{{ACALSim}: A Scalable Parallel Simulation Framework
  for High-Performance System Design Space Exploration}.
\newblock
\showeprint[arxiv]{2605.22936}


\bibitem[Malhotra et~al\mbox{.}(2017)]%
        {malhotra2017partejas}
\bibfield{author}{\bibinfo{person}{Geetika Malhotra},
  \bibinfo{person}{Rajshekar Kalayappan}, \bibinfo{person}{Seep Goel},
  \bibinfo{person}{Pooja Aggarwal}, \bibinfo{person}{Abhishek Sagar}, {and}
  \bibinfo{person}{Smruti~R. Sarangi}.} \bibinfo{year}{2017}\natexlab{}.
\newblock \showarticletitle{{ParTejas}: A Parallel Simulator for Multicore
  Processors}.
\newblock \bibinfo{journal}{\emph{ACM Transactions on Modeling and Computer
  Simulation}} \bibinfo{volume}{27}, \bibinfo{number}{3}
  (\bibinfo{year}{2017}), \bibinfo{pages}{1--24}.
\newblock
\href{https://doi.org/10.1145/3077582}{doi:\nolinkurl{10.1145/3077582}}


\bibitem[Mytkowicz et~al\mbox{.}(2009)]%
        {mytkowicz2009wrong}
\bibfield{author}{\bibinfo{person}{Todd Mytkowicz}, \bibinfo{person}{Amer
  Diwan}, \bibinfo{person}{Matthias Hauswirth}, {and} \bibinfo{person}{Peter~F.
  Sweeney}.} \bibinfo{year}{2009}\natexlab{}.
\newblock \showarticletitle{Producing Wrong Data Without Doing Anything
  Obviously Wrong!}. In \bibinfo{booktitle}{\emph{Proceedings of the 14th
  International Conference on Architectural Support for Programming Languages
  and Operating Systems (ASPLOS)}}. \bibinfo{pages}{265--276}.
\newblock
\href{https://doi.org/10.1145/1508244.1508275}{doi:\nolinkurl{10.1145/1508244.1508275}}


\bibitem[Olgun et~al\mbox{.}(2023)]%
        {olgun2023pidram}
\bibfield{author}{\bibinfo{person}{Ataberk Olgun}, \bibinfo{person}{Juan
  {G{\'o}mez Luna}}, \bibinfo{person}{Konstantinos Kanellopoulos},
  \bibinfo{person}{Behzad Salami}, \bibinfo{person}{Hasan Hassan},
  \bibinfo{person}{O{\u{g}}uz Ergin}, {and} \bibinfo{person}{Onur Mutlu}.}
  \bibinfo{year}{2023}\natexlab{}.
\newblock \showarticletitle{{PiDRAM}: A Holistic End-to-end {FPGA}-based
  Framework for {Processing-in-DRAM}}.
\newblock \bibinfo{journal}{\emph{ACM Transactions on Architecture and Code
  Optimization}} \bibinfo{volume}{20}, \bibinfo{number}{1}
  (\bibinfo{year}{2023}), \bibinfo{pages}{1--31}.
\newblock
\href{https://doi.org/10.1145/3563697}{doi:\nolinkurl{10.1145/3563697}}


\bibitem[Park et~al\mbox{.}(2026)]%
        {park2026gem5}
\bibfield{author}{\bibinfo{person}{Haneul Park}, \bibinfo{person}{Siddharth
  Agarwal}, \bibinfo{person}{Pradyun Narkadamilli}, \bibinfo{person}{Kiung
  Jung}, \bibinfo{person}{Yongjun Park}, \bibinfo{person}{Ipoom Jeong}, {and}
  \bibinfo{person}{Nam~Sung Kim}.} \bibinfo{year}{2026}\natexlab{}.
\newblock \showarticletitle{Compiler and System Optimizations for Gem5
  Simulator}. In \bibinfo{booktitle}{\emph{Proceedings of the IEEE
  International Symposium on Performance Analysis of Systems and Software
  (ISPASS)}}. \bibinfo{pages}{149--160}.
\newblock
\href{https://doi.org/10.1109/ISPASS69572.2026.00024}{doi:\nolinkurl{10.1109/ISPASS69572.2026.00024}}


\bibitem[Patel et~al\mbox{.}(2011)]%
        {patel2011marss}
\bibfield{author}{\bibinfo{person}{Avadh Patel}, \bibinfo{person}{Furat Afram},
  \bibinfo{person}{Shunfei Chen}, {and} \bibinfo{person}{Kanad Ghose}.}
  \bibinfo{year}{2011}\natexlab{}.
\newblock \showarticletitle{{MARSS}: A Full System Simulator for Multicore x86
  {CPUs}}. In \bibinfo{booktitle}{\emph{Proceedings of the 48th Design
  Automation Conference (DAC)}}. \bibinfo{pages}{1050--1055}.
\newblock
\href{https://doi.org/10.1145/2024724.2024954}{doi:\nolinkurl{10.1145/2024724.2024954}}


\bibitem[Ren et~al\mbox{.}(2012)]%
        {ren2012hornet}
\bibfield{author}{\bibinfo{person}{Pengju Ren}, \bibinfo{person}{Mieszko Lis},
  \bibinfo{person}{Myong~Hyon Cho}, \bibinfo{person}{Keun~Sup Shim},
  \bibinfo{person}{Christopher~W. Fletcher}, \bibinfo{person}{Omer Khan},
  \bibinfo{person}{Nanning Zheng}, {and} \bibinfo{person}{Srinivas Devadas}.}
  \bibinfo{year}{2012}\natexlab{}.
\newblock \showarticletitle{{HORNET}: A Cycle-Level Multicore Simulator}.
\newblock \bibinfo{journal}{\emph{IEEE Transactions on Computer-Aided Design of
  Integrated Circuits and Systems}} \bibinfo{volume}{31}, \bibinfo{number}{6}
  (\bibinfo{year}{2012}), \bibinfo{pages}{890--903}.
\newblock
\href{https://doi.org/10.1109/TCAD.2012.2184760}{doi:\nolinkurl{10.1109/TCAD.2012.2184760}}


\bibitem[Sanchez and Kozyrakis(2013)]%
        {sanchez2013zsim}
\bibfield{author}{\bibinfo{person}{Daniel Sanchez} {and}
  \bibinfo{person}{Christos Kozyrakis}.} \bibinfo{year}{2013}\natexlab{}.
\newblock \showarticletitle{{ZSim}: Fast and Accurate Microarchitectural
  Simulation of Thousand-Core Systems}. In
  \bibinfo{booktitle}{\emph{Proceedings of the 40th Annual International
  Symposium on Computer Architecture (ISCA)}}. \bibinfo{pages}{475--486}.
\newblock
\href{https://doi.org/10.1145/2485922.2485963}{doi:\nolinkurl{10.1145/2485922.2485963}}


\bibitem[Sarangi et~al\mbox{.}(2015)]%
        {sarangi2015tejas}
\bibfield{author}{\bibinfo{person}{Smruti~R. Sarangi},
  \bibinfo{person}{Rajshekar Kalayappan}, \bibinfo{person}{Prathmesh
  Kallurkar}, \bibinfo{person}{Seep Goel}, {and} \bibinfo{person}{Eldhose
  Peter}.} \bibinfo{year}{2015}\natexlab{}.
\newblock \showarticletitle{{Tejas}: A {Java} Based Versatile
  Micro-Architectural Simulator}. In \bibinfo{booktitle}{\emph{Proceedings of
  the 25th International Workshop on Power and Timing Modeling, Optimization
  and Simulation (PATMOS)}}. \bibinfo{pages}{47--54}.
\newblock
\href{https://doi.org/10.1109/PATMOS.2015.7347586}{doi:\nolinkurl{10.1109/PATMOS.2015.7347586}}


\bibitem[Schnarr and Larus(1998)]%
        {schnarr1998fastsim}
\bibfield{author}{\bibinfo{person}{Eric Schnarr} {and}
  \bibinfo{person}{James~R. Larus}.} \bibinfo{year}{1998}\natexlab{}.
\newblock \showarticletitle{Fast Out-of-Order Processor Simulation Using
  Memoization}. In \bibinfo{booktitle}{\emph{Proceedings of the 8th
  International Conference on Architectural Support for Programming Languages
  and Operating Systems (ASPLOS)}}. \bibinfo{pages}{283--294}.
\newblock
\href{https://doi.org/10.1145/291069.291063}{doi:\nolinkurl{10.1145/291069.291063}}


\bibitem[Schnarr et~al\mbox{.}(2001)]%
        {schnarr2001facile}
\bibfield{author}{\bibinfo{person}{Eric~C. Schnarr}, \bibinfo{person}{Mark~D.
  Hill}, {and} \bibinfo{person}{James~R. Larus}.}
  \bibinfo{year}{2001}\natexlab{}.
\newblock \showarticletitle{Facile: A Language and Compiler for
  High-Performance Processor Simulators}. In
  \bibinfo{booktitle}{\emph{Proceedings of the ACM SIGPLAN Conference on
  Programming Language Design and Implementation (PLDI)}}.
  \bibinfo{pages}{321--331}.
\newblock
\href{https://doi.org/10.1145/378795.378864}{doi:\nolinkurl{10.1145/378795.378864}}


\bibitem[Sherwood et~al\mbox{.}(2002)]%
        {sherwood2002simpoint}
\bibfield{author}{\bibinfo{person}{Timothy Sherwood}, \bibinfo{person}{Erez
  Perelman}, \bibinfo{person}{Greg Hamerly}, {and} \bibinfo{person}{Brad
  Calder}.} \bibinfo{year}{2002}\natexlab{}.
\newblock \showarticletitle{Automatically Characterizing Large Scale Program
  Behavior}. In \bibinfo{booktitle}{\emph{Proceedings of the 10th International
  Conference on Architectural Support for Programming Languages and Operating
  Systems (ASPLOS)}}. \bibinfo{pages}{45--57}.
\newblock
\href{https://doi.org/10.1145/605397.605403}{doi:\nolinkurl{10.1145/605397.605403}}


\bibitem[Steiner et~al\mbox{.}(2022)]%
        {steiner2022dramsys}
\bibfield{author}{\bibinfo{person}{Lukas Steiner}, \bibinfo{person}{Matthias
  Jung}, \bibinfo{person}{Felipe~S. Prado}, \bibinfo{person}{Kirill Bykov},
  {and} \bibinfo{person}{Norbert Wehn}.} \bibinfo{year}{2022}\natexlab{}.
\newblock \showarticletitle{{DRAMSys4.0}: An Open-Source Simulation Framework
  for In-Depth {DRAM} Analyses}.
\newblock \bibinfo{journal}{\emph{International Journal of Parallel
  Programming}} \bibinfo{volume}{50}, \bibinfo{number}{2}
  (\bibinfo{year}{2022}), \bibinfo{pages}{217--242}.
\newblock
\href{https://doi.org/10.1007/s10766-022-00727-4}{doi:\nolinkurl{10.1007/s10766-022-00727-4}}


\bibitem[Tine et~al\mbox{.}(2021)]%
        {tine2021vortex}
\bibfield{author}{\bibinfo{person}{Blaise Tine},
  \bibinfo{person}{Krishna~Praveen Yalamarthy}, \bibinfo{person}{Fares
  Elsabbagh}, {and} \bibinfo{person}{Hyesoon Kim}.}
  \bibinfo{year}{2021}\natexlab{}.
\newblock \showarticletitle{Vortex: Extending the {RISC-V} {ISA} for {GPGPU}
  and {3D}-Graphics}. In \bibinfo{booktitle}{\emph{Proceedings of the 54th
  Annual IEEE/ACM International Symposium on Microarchitecture (MICRO)}}.
  \bibinfo{pages}{754--766}.
\newblock
\href{https://doi.org/10.1145/3466752.3480128}{doi:\nolinkurl{10.1145/3466752.3480128}}


\bibitem[Umeike et~al\mbox{.}(2023)]%
        {umeike2023profiling}
\bibfield{author}{\bibinfo{person}{Johnson Umeike}, \bibinfo{person}{Neel
  Patel}, \bibinfo{person}{Alex Manley}, \bibinfo{person}{Amin Mamandipoor},
  \bibinfo{person}{Heechul Yun}, {and} \bibinfo{person}{Mohammad Alian}.}
  \bibinfo{year}{2023}\natexlab{}.
\newblock \showarticletitle{Profiling gem5 Simulator}. In
  \bibinfo{booktitle}{\emph{Proceedings of the IEEE International Symposium on
  Performance Analysis of Systems and Software (ISPASS)}}.
  \bibinfo{pages}{103--113}.
\newblock
\href{https://doi.org/10.1109/ISPASS57527.2023.00019}{doi:\nolinkurl{10.1109/ISPASS57527.2023.00019}}


\bibitem[{Vortex Project}(2026)]%
        {vortexpr}
\bibfield{author}{\bibinfo{person}{{Vortex Project}}.}
  \bibinfo{year}{2026}\natexlab{}.
\newblock \bibinfo{title}{{SimX}: One Lean {SimObject} Kernel, Faster and
  Smaller, Cycle-Exact}.
\newblock \bibinfo{howpublished}{Pull request 515,
  \url{https://github.com/vortexgpgpu/vortex/pull/515}}.
\newblock


\bibitem[Walsh and Sirer(2004)]%
        {walsh2004staged}
\bibfield{author}{\bibinfo{person}{Kevin Walsh} {and}
  \bibinfo{person}{Emin~G{\"u}n Sirer}.} \bibinfo{year}{2004}\natexlab{}.
\newblock \showarticletitle{Staged Simulation: A General Technique for
  Improving Simulation Scale and Performance}.
\newblock \bibinfo{journal}{\emph{ACM Transactions on Modeling and Computer
  Simulation}} \bibinfo{volume}{14}, \bibinfo{number}{2}
  (\bibinfo{year}{2004}), \bibinfo{pages}{170--195}.
\newblock
\href{https://doi.org/10.1145/985793.985797}{doi:\nolinkurl{10.1145/985793.985797}}


\bibitem[Wu et~al\mbox{.}(2011)]%
        {wu2011ship}
\bibfield{author}{\bibinfo{person}{Carole-Jean Wu}, \bibinfo{person}{Aamer
  Jaleel}, \bibinfo{person}{Will Hasenplaugh}, \bibinfo{person}{Margaret
  Martonosi}, \bibinfo{person}{Simon~C. {Steely Jr.}}, {and}
  \bibinfo{person}{Joel Emer}.} \bibinfo{year}{2011}\natexlab{}.
\newblock \showarticletitle{{SHiP}: Signature-Based Hit Predictor for High
  Performance Caching}. In \bibinfo{booktitle}{\emph{Proceedings of the 44th
  Annual IEEE/ACM International Symposium on Microarchitecture (MICRO)}}.
  \bibinfo{pages}{430--441}.
\newblock
\href{https://doi.org/10.1145/2155620.2155671}{doi:\nolinkurl{10.1145/2155620.2155671}}


\bibitem[Wunderlich et~al\mbox{.}(2003)]%
        {wunderlich2003smarts}
\bibfield{author}{\bibinfo{person}{Roland~E. Wunderlich},
  \bibinfo{person}{Thomas~F. Wenisch}, \bibinfo{person}{Babak Falsafi}, {and}
  \bibinfo{person}{James~C. Hoe}.} \bibinfo{year}{2003}\natexlab{}.
\newblock \showarticletitle{{SMARTS}: Accelerating Microarchitecture Simulation
  via Rigorous Statistical Sampling}. In \bibinfo{booktitle}{\emph{Proceedings
  of the 30th Annual International Symposium on Computer Architecture (ISCA)}}.
  \bibinfo{pages}{84--95}.
\newblock
\href{https://doi.org/10.1109/ISCA.2003.1206991}{doi:\nolinkurl{10.1109/ISCA.2003.1206991}}


\bibitem[Wunderlich et~al\mbox{.}(2006)]%
        {wunderlich2006tomacs}
\bibfield{author}{\bibinfo{person}{Roland~E. Wunderlich},
  \bibinfo{person}{Thomas~F. Wenisch}, \bibinfo{person}{Babak Falsafi}, {and}
  \bibinfo{person}{James~C. Hoe}.} \bibinfo{year}{2006}\natexlab{}.
\newblock \showarticletitle{Statistical Sampling of Microarchitecture
  Simulation}.
\newblock \bibinfo{journal}{\emph{ACM Transactions on Modeling and Computer
  Simulation}} \bibinfo{volume}{16}, \bibinfo{number}{3}
  (\bibinfo{year}{2006}), \bibinfo{pages}{197--224}.
\newblock
\href{https://doi.org/10.1145/1147224.1147225}{doi:\nolinkurl{10.1145/1147224.1147225}}


\bibitem[Ya{\u{g}}l{\i}k{\c{c}}{\i} et~al\mbox{.}(2022)]%
        {yaglikci2022hira}
\bibfield{author}{\bibinfo{person}{A.~Giray Ya{\u{g}}l{\i}k{\c{c}}{\i}},
  \bibinfo{person}{Ataberk Olgun}, \bibinfo{person}{Minesh Patel},
  \bibinfo{person}{Haocong Luo}, \bibinfo{person}{Hasan Hassan},
  \bibinfo{person}{Lois Orosa}, \bibinfo{person}{O{\u{g}}uz Ergin}, {and}
  \bibinfo{person}{Onur Mutlu}.} \bibinfo{year}{2022}\natexlab{}.
\newblock \showarticletitle{{HiRA}: Hidden Row Activation for Reducing Refresh
  Latency of Off-the-Shelf {DRAM} Chips}. In
  \bibinfo{booktitle}{\emph{Proceedings of the 55th IEEE/ACM International
  Symposium on Microarchitecture (MICRO)}}. \bibinfo{pages}{815--834}.
\newblock
\href{https://doi.org/10.1109/MICRO56248.2022.00062}{doi:\nolinkurl{10.1109/MICRO56248.2022.00062}}


\bibitem[Yourst(2007)]%
        {yourst2007ptlsim}
\bibfield{author}{\bibinfo{person}{Matt~T. Yourst}.}
  \bibinfo{year}{2007}\natexlab{}.
\newblock \showarticletitle{{PTLsim}: A Cycle Accurate Full System x86-64
  Microarchitectural Simulator}. In \bibinfo{booktitle}{\emph{Proceedings of
  the IEEE International Symposium on Performance Analysis of Systems and
  Software (ISPASS)}}. \bibinfo{pages}{23--34}.
\newblock
\href{https://doi.org/10.1109/ISPASS.2007.363733}{doi:\nolinkurl{10.1109/ISPASS.2007.363733}}


\end{thebibliography}
\end{document}